\documentclass[aps,prl,reprint,superscriptaddress,longbibliography,floatfix]{revtex4-2}

\usepackage[T1]{fontenc}
\usepackage[utf8]{inputenc}
\usepackage{amsmath,amssymb,mathtools}
\usepackage{graphicx}
\usepackage{eso-pic}
\usepackage{siunitx}
\usepackage{xcolor}
\usepackage{microtype}
\usepackage[colorlinks=true,linkcolor=blue,citecolor=blue,urlcolor=blue]{hyperref}
\newcommand{\SMrefs}{Refs.~\cite{FeyKapferSchmidt2019,VodolaLeporiErcolessiPupillo2016,OrusVidal2008}}
\newcommand{\SMnocite}{\nocite{FeyKapferSchmidt2019,VodolaLeporiErcolessiPupillo2016,OrusVidal2008}}%
\usepackage{orcidlink}
\usepackage{placeins}

\graphicspath{{figures/}}

\newcommand{\UIsingTrunc}{0.504302607}

\newcommand{\UstarErrMax}{1.0\times10^{-4}}
\newcommand{\UstarDevMax}{6\times10^{-5}}
\newcommand{\UstarNDMax}{1.4}
\newcommand{\UstarErrRangeLo}{1.2\times10^{-5}}
\newcommand{\UstarErrRangeHi}{1.0\times10^{-4}}
\newcommand{\UstarNDSigTwo}{-0.60}
\newcommand{\UstarNDSigOne}{-1.33}
\newcommand{\UstarNDSigHalf}{+0.37}
\newcommand{\UstarNDSigQuarter}{-0.58}
\newcommand{\UstarChiSq}{2.6}
\newcommand{\UstarPValue}{0.63}
\newcommand{\FixedLMaxDev}{1.1\times10^{-3}}
\newcommand{\FixedLRatioLoWord}{four}
\newcommand{\FixedLRatioHiWord}{eleven}

\newcommand{\SlopeFormDiffRange}{(1$--$6)\times10^{-5}}

\newcommand{\UstarNN}{0.504300(5)}
\newcommand{\NNNDMax}{0.6}

\newcommand{\GammacErrMax}{5\times10^{-6}}
\newcommand{\GammacErrRange}{(0.4$--$5)\times10^{-6}}
\newcommand{\GammacOrdersWord}{three}

\newcommand{\GammacSlopeShiftHalfWord}{half}

\newcommand{\GammacNN}{1.0000001(2)}
\newcommand{\GridSpacingMax}{2\times10^{-6}}

\newcommand{\ChiMax}{1024}

\newcommand{\ChiLadderMin}{512}
\newcommand{\ChiLadderMax}{1024}

\newcommand{\LMin}{256}

\newcommand{\ChiCheck}{1280}

\newcommand{\ExpNDMaxWord}{one}

\newcommand{\TowerNNDevMax}{0.012}
\newcommand{\TowerKMax}{8}
\newcommand{\LnXiMin}{7.1}

\newcommand{\TowerChiMaxLR}{1024}

\newcommand{\ParityChiMin}{128}
\newcommand{\ParityChiMax}{512}

\newcommand{\ParityLevelsWord}{nine}
\newcommand{\ChiTM}{512}
\newcommand{\NCritLevelsWord}{seven}
\newcommand{\TMCritAgreePct}{2}

\newcommand{\ChiCorr}{1024}

\newcommand{\CorrConstPct}{0.4}

\newcommand{\RCorrConst}{0.01}
\newcommand{\CorrCollapsePct}{4}
\newcommand{\CorrRMin}{8}

\newcommand{\CorrRmaxSigTwo}{100}%

\begin{document}

\title{Resolving the Criticality of the Long-Range Antiferromagnetic Ising Chain \texorpdfstring{\\}{} by Finite-Size Scaling with Infinite Boundary Conditions}

\author{Qi Yang\,\orcidlink{0000-0002-7325-3100}}
\email{qiyang@mail.ustc.edu.cn}
\affiliation{Institute for Theoretical Physics, University of Amsterdam, 1098 XH Amsterdam, The Netherlands}

\author{Hong-Hao Tu\,\orcidlink{0000-0003-0047-6087}}
\affiliation{Faculty of Physics and Arnold Sommerfeld Center for Theoretical Physics, Ludwig-Maximilians-Universit\"at M\"unchen, 80333 Munich, Germany}

\author{Youjin Deng\,\orcidlink{0000-0001-9743-4013}}
\affiliation{Department of Modern Physics, University of Science and Technology of China, Hefei, Anhui 230026, China}

\author{Philippe Corboz\,\orcidlink{0000-0003-1024-1230}}
\affiliation{Institute for Theoretical Physics, University of Amsterdam, 1098 XH Amsterdam, The Netherlands}

\date{\today}

\begin{abstract}
Whether antiferromagnetic interactions decaying as $r^{-(1+\sigma)}$ change the Ising criticality of the transverse-field Ising chain has been debated for over a decade. We introduce finite-size scaling with infinite boundary conditions, in which the finite system is an interval of an infinite matrix product state and the bond dimension is extrapolated to infinity at fixed interval length. We apply this method to ground states obtained with transfer-matrix calculus, an approach introduced by two of us that keeps the long-range couplings exact in the thermodynamic limit. For $1/4\leq\sigma\leq2$, we determine the critical Binder cumulant of an interval with an uncertainty of at most $\UstarErrMax$. The critical field has an uncertainty of at most $\GammacErrMax$, up to \GammacOrdersWord{} orders of magnitude smaller than in previous studies. The cumulant agrees with the prediction of the Ising conformal field theory (CFT), $\UIsingTrunc\ldots$, within $\UstarDevMax$. The exponents $\eta$ and $\nu$, the central charge, and the boundary conformal tower in the entanglement spectrum also agree with the Ising CFT predictions. We show that the long-range tail of the interaction couples to the gapped uniform magnetization and induces an irrelevant interaction between energy densities, with a renormalization-group eigenvalue of $-(1+2\sigma)$.
\end{abstract}

\maketitle

Long-range interactions can change both the universality class and the
conformal structure of a critical point~\cite{DefenuCodelloRuffoTrombettoni2020,Defenu2023,PaulosRychkovVanReesZan2016,BehanLauriaNocchiVanVliet2024}.  A sufficiently slowly decaying power-law
coupling of the order parameter can give rise to long-range
criticality~\cite{FisherMaNickel1972}, which in quantum chains is in general
not Lorentz invariant~\cite{DuttaBhattacharjee2001,MaghrebiGongFossFeigGorshkov2016,DefenuTrombettoniRuffo2017}.
The precise boundary between long-range and short-range critical behavior remains under debate~\cite{Sak1973,HonkonenNalimov1989,LuijtenBlote2002,Picco2012,BlanchardPiccoRajabpour2013,AngeliniParisiRicciTersenghi2014,Defenu2015,BehanRastelliRychkovZan2017,HoritaSuwaTodo2017,XiaoLiuFanDeng2025Sak,LiFanChenDeng2026LRQuantumCriticality}.

A particularly interesting case is the transverse-field Ising chain with
antiferromagnetic couplings decaying as $r^{-(1+\sigma)}$ with $\sigma>0$.  Over the past
decade, fidelity-susceptibility, density-matrix renormalization-group, and
quantum Monte Carlo studies have found thermal and order-parameter exponents close
to the Ising values~\cite{Sun2017AFMLRIsing,PueblaMartyPlenio2019,Koziol2021}.
Studies of the conformal structure at $1/4\le\sigma\le2$, however, found deviations from Ising conformal field theory (CFT)~\cite{BelavinPolyakovZamolodchikov1984} predictions.  The central
charge obtained from the entanglement entropy exceeded the Ising value~\cite{KoffelLewensteinTagliacozzo2012,KaicherVodolaJaeger2023}.  The correlation function departed from the conformal form at small $\sigma$,
and the critical Binder cumulant drifted from its short-range value as $\sigma$
decreased~\cite{KimKimKim2024NQS}.  Two studies concluded that the chain departs from
Ising criticality.  Reference~\cite{KoffelLewensteinTagliacozzo2012} proposed new
universal behavior for slowly decaying couplings, and
Ref.~\cite{KimKimKim2024NQS}
reported a breakdown of conformal invariance.  Whether the chain flows to the
local Ising CFT remains open.

\begin{figure}[t]
\centering
\includegraphics[width=\columnwidth]{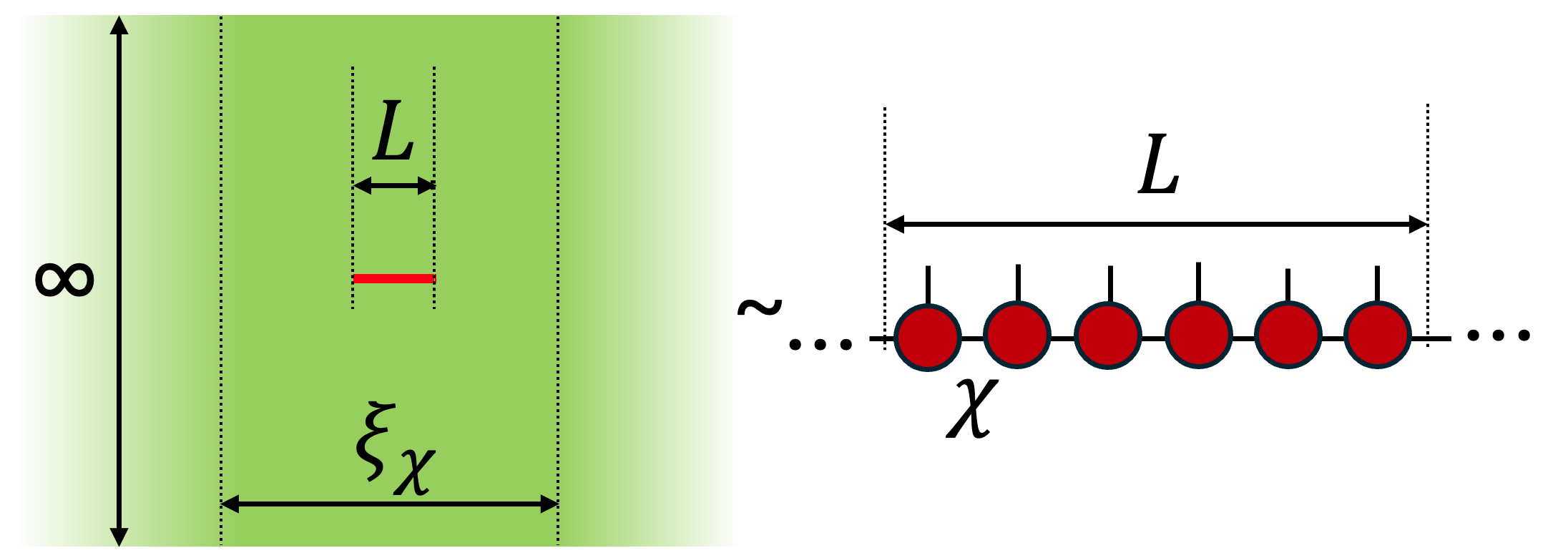}
\caption{Schematic correspondence between an $L$-site interval (red) of a
critical infinite matrix product state (iMPS) and a segment in the infinite
Euclidean plane (vertical axis: imaginary time).  At finite bond dimension
$\chi$, the iMPS has a finite correlation length $\xi_\chi$ and approximates
the critical theory on scales well below $\xi_\chi$ (solid green), while finite-$\chi$
effects dominate at larger scales (fading green).  For $L\ll\xi_\chi$, the
interval corresponds to a segment in the critical plane, with the rest of the
chain providing its infinite boundary conditions.}
\label{fig:concept}
\end{figure}

For a given geometry and boundary condition, the critical Binder cumulant
depends only on the universality class and thus provides a
quantitative test of
universality~\cite{Binder1981BlockDistribution,PrivmanFisher1984,BloteCardyNightingale1986,KamieniarzBlote1993,SalasSokal2000,Selke2007CriticalBinder,LuijtenBlote2002,HoritaSuwaTodo2017,KimKimKim2024NQS}.
However, corrections to scaling make the cumulant converge slowly with the system size.  In the antiferromagnetic chain, the competing couplings cause
long autocorrelation times in quantum Monte Carlo simulations~\cite{Koziol2021}.
Matrix product state calculations on finite chains require a matrix product operator (MPO) whose
bond dimension grows linearly with the chain length.
Finite-chain studies have been limited to a few hundred
sites~\cite{Sun2017AFMLRIsing,PueblaMartyPlenio2019,KimKimKim2024NQS}.  An infinite matrix product state
(iMPS)~\cite{FannesNachtergaeleWerner1992,OstlundRommer1995,Vidal2007,McCulloch2008}
works directly in the thermodynamic limit, where it faces two problems.
First, the exact couplings correspond to an MPO with infinitely many
exponential terms.  The standard MPO approach approximates the couplings by a finite sum
of exponentials~\cite{Crosswhite2008,Pirvu2010,Zaletel2015}.  Such couplings
decay exponentially, so the approximated chain is short-ranged and flows to the
Ising CFT by construction.  Second, an iMPS has no system size for finite-size
scaling.  The standard remedy, finite-entanglement scaling (FES), uses the correlation length $\xi_\chi$ set by the bond dimension $\chi$ as an effective system size~\cite{Tagliacozzo2008,Pollmann2009,Pirvu2012,Stojevic2015,Vanhecke2019ScalingHypothesis}.
In this framework, an interval of length $L$ enters through the ratio
$L/\xi_\chi$. Previous iMPS studies of the cumulant kept this ratio
fixed~\cite{WestGarciaSaezWei2015,PillayMcCulloch2019Cumulants}, so the
resulting cumulant depends on the chosen value of the ratio.

In this Letter, we overcome both limitations.  First, we variationally optimize
an iMPS with the exact power-law couplings using transfer-matrix calculus (TMC),
a method two of us introduced
recently~\cite{Yang2026TransferMatrixFunctions,YangCorboz2026}.  Second, we
perform finite-size scaling (FSS)~\cite{FisherBarber1972,PrivmanFisher1984} by
viewing an interval of length $L$ in the iMPS as a finite system, with the rest
of the chain providing infinite boundary
conditions~\cite{PhienVidalMcCulloch2012IBC}.  Here $L$ is the system size, and
$\chi$ is only a convergence parameter, because we extrapolate to $\chi\to\infty$ at fixed $L$.  As $L\to\infty$, the critical Binder cumulant then approaches the universal value for an interval in the infinite plane of the critical theory (Fig.~\ref{fig:concept}). We compute this value exactly for the Ising CFT in Sec.~\textcolor{blue}{S1} of the Supplemental Material (SM)~\cite{SM}\SMnocite.

With these two advances, we determine the critical field with uncertainties up
to \GammacOrdersWord{} orders of magnitude smaller than in previous studies.  From $\sigma=2$ down to $\sigma=1/4$, the critical cumulant agrees with the
Ising CFT prediction within $\UstarDevMax$.  The exponents, the central
charge, and the boundary
conformal tower in the entanglement spectrum also agree with the Ising
predictions.  We further provide a field-theoretic explanation for the stability of the Ising
fixed point.

\paragraph{Model and ground-state optimization.}
We consider the Hamiltonian \begin{equation} H=J\sum_i\sum_{r=1}^{\infty}\frac{X_iX_{i+r}}{r^{1+\sigma}}-\Gamma\sum_iZ_i , \label{eq:lrm-hamiltonian} \end{equation} with Pauli operators $X_i$ and $Z_i$, transverse field $\Gamma$, antiferromagnetic coupling $J=+1$, and $\sigma>0$, for which the couplings are summable and require no Kac normalization.  We focus on
$\sigma=2$, $1$, $1/2$, and $1/4$.  At $\sigma=\infty$, Eq.~\eqref{eq:lrm-hamiltonian} reduces to the
nearest-neighbor chain, with critical field $\Gamma_c=1$~\cite{Pfeuty1970}.  Near the critical point, the iMPS at finite $\chi$ can develop N\'eel order.
To accommodate this order within a single-site unit cell, we apply the
sublattice rotation $X_j\to(-1)^jX_j$.  In this rotated frame, the couplings
alternate in sign, $J_r=(-1)^rr^{-(1+\sigma)}$, and the staggered magnetization of an
interval of $L$ sites becomes $M_L=\sum_{j=1}^LX_j$.

Using TMC, we express the interaction energy per site, summed over all
distances, in terms of a matrix function of the iMPS transfer
matrix~\cite{Yang2026TransferMatrixFunctions}.  This
matrix function is defined by the generating function of the couplings,
$F_J(z)=\sum_rJ_rz^{r-1}={\rm Li}_{1+\sigma}(-z)/z$, where ${\rm Li}_s$ is the
polylogarithm.  Evaluated at the transfer matrix, $F_J$ sums the power-law
tail without truncation.  The gradient and the effective Hamiltonians of the
variational uniform matrix product state (VUMPS)
algorithm~\cite{ZaunerStauber2018} are obtained from derivatives of this
matrix function~\cite{YangCorboz2026} (SM, Sec.~\textcolor{blue}{S2}).  With a
$\mathbb Z_2$-symmetric VUMPS implementation on GPUs,
we optimize states on grids in $\Gamma$ with spacing at most $\GridSpacingMax$ and
with bond dimensions up to $\chi=\ChiMax$ for all four values of $\sigma$.  For $\sigma=1/4$,
we additionally optimize states with $\chi=\ChiCheck$ to check the convergence in
$\chi$ (SM, Sec.~\textcolor{blue}{S3}).  We obtain the correlation length $\xi_\chi$ of the
order parameter from the leading positive eigenvalue of the transfer-matrix
sector that is odd under spin flip.

\paragraph{Finite-size scaling with infinite boundary conditions.}
We consider the Binder cumulant of an interval of $L$ sites,
$U=1-\langle M_L^4\rangle/(3\langle M_L^2\rangle^2)$, in a state of bond
dimension $\chi$.  A recursion in $L$
between the left and right environments of a single state, a variant of
earlier methods~\cite{WestGarciaSaezWei2015,PillayMcCulloch2019Cumulants}, gives
$\langle M_L^2\rangle$ and $\langle M_L^4\rangle$ for every $L$ (SM, Sec.~\textcolor{blue}{S2}).  The critical value of $U$ depends on the boundary conditions~\cite{Selke2006CriticalBinder,Selke2007CriticalBinder,LamacraftFendley2008}, which we fix by taking $\chi\to\infty$ at fixed $L$ before taking $L\to\infty$, \begin{equation} U(L,\Gamma)\equiv\lim_{\chi\to\infty}U(L,\Gamma,\chi), \quad U^*=\lim_{L\to\infty}U(L,\Gamma_c). \label{eq:ibc-limit} \end{equation} The second limit corresponds to FSS of an interval in the infinite plane (Fig.~\ref{fig:concept}). In this geometry, the two- and four-point functions of the Ising CFT~\cite{DiFrancescoSaleurZuber1987} give the exact value $U^*_{\rm Ising}=\UIsingTrunc\ldots$ (SM, Sec.~\textcolor{blue}{S1}).

We locate the critical point and determine the critical cumulant by the crossing method~\cite{Binder1981BlockDistribution,Binder1981CoarseGraining}.  As functions of
$\Gamma$, the cumulants of intervals of $L$ and $2L$ sites cross at a field
$\Gamma_\times(L)$, where both take the value $U_\times(L)$.  As $L$ grows, the crossing
approaches the critical point, $\Gamma_\times(L)\to\Gamma_c$ and
$U_\times(L)\to U^*$.  Following the order of limits in Eq.~\eqref{eq:ibc-limit}, we first extrapolate
the crossings obtained at finite $\chi$ to $\chi\to\infty$ at fixed $L$ (End Matter).
We then fit the extrapolated crossings to
\begin{equation}
\begin{aligned}
U_\times(L)&=U^*+u_1L^{-3/4}+u_2L^{-3/2},\\
\Gamma_\times(L)&=\Gamma_c+\gamma_1L^{-7/4}+\gamma_2L^{-5/2},
\end{aligned}
\label{eq:outer}
\end{equation}
where the corrections $L^{-3/4}$ and $L^{-3/2}$ arise at first and second order in the
ratio of the linear analytic background of $\langle M_L^2\rangle$ to its Ising
critical scaling $\propto L^{7/4}$, as in the nearest-neighbor chain. Each correction to $\Gamma_\times(L)$ carries
an additional factor $L^{-1/\nu}=L^{-1}$, where $\nu=1$ is the correlation-length
exponent of the Ising CFT (End Matter; SM,
Sec.~\textcolor{blue}{S3}).  This procedure determines $\Gamma_c$ to within
$\GammacErrRange$ (Table~\ref{tab:summary}).

\begin{table*}[!t]
\caption{Critical data of the long-range antiferromagnetic transverse-field Ising chain of Eq.~\eqref{eq:lrm-hamiltonian}.  For
each $\sigma$, the rows give the first matrix product state (MPS)
study of the critical line~\cite{KoffelLewensteinTagliacozzo2012}, the latest study of the
cumulant, with neural quantum states (NQS)~\cite{KimKimKim2024NQS}, and this
work.  At $\sigma=1/4$, the first row is a study with fermionic Gaussian
states~\cite{KaicherVodolaJaeger2023}.  The column $U^*_{\rm Ising}$ gives $U^*$ of the Ising CFT in the geometry of
each study, an interval for this work and a periodic chain for
NQS~\cite{LamacraftFendley2008}.  Values extracted from figures, for which no error is published, are marked by $\approx$.  Table~\textcolor{blue}{S1} lists further estimates.}
\label{tab:summary}
\begin{ruledtabular}
\begin{tabular}{llS[table-format=\approx1.7(1)]S[table-format=1.3(2)]S[table-format=\approx1.5(1)]S[table-format=\approx1.3(1)]S[table-format=1.6(2)]S[table-format=1.6]}
$\sigma$ & method & {$\Gamma_c$} & {$\nu$} & {$\eta$} & {$c$} & {$U^*$} & {$U^*_{\rm Ising}$} \\
\hline
$\infty$ & exact & 1 & 1 & {1/4} & {1/2} &  & \\
\hline
2 & MPS~\cite{KoffelLewensteinTagliacozzo2012} & 0.837 &  & \approx0.251 & \approx0.55 &  \\
 & NQS~\cite{KimKimKim2024NQS} & 0.8413(12) & 1.00(4) & 0.2510(4) & 0.496(5) & 0.514(3) & 0.52287 \\
 & {\fontseries{b}\selectfont iMPS (this work)} & \fontseries{b}\selectfont 0.8413556(4) & \fontseries{b}\selectfont 0.994(14) & \fontseries{b}\selectfont 0.25000(4) & \fontseries{b}\selectfont 0.499(3) & \fontseries{b}\selectfont 0.504296(12) & 0.504303 \\
\hline
1 & MPS~\cite{KoffelLewensteinTagliacozzo2012} & 0.714 &  & \approx0.247 & \approx0.56 &  \\
 & NQS~\cite{KimKimKim2024NQS} & 0.7168(11) & 1.00(2) & 0.2518(7) & 0.502(5) & 0.5248(4) & 0.52287 \\
 & {\fontseries{b}\selectfont iMPS (this work)} & \fontseries{b}\selectfont 0.7169120(9) & \fontseries{b}\selectfont 0.995(11) & \fontseries{b}\selectfont 0.25003(9) & \fontseries{b}\selectfont 0.498(4) & \fontseries{b}\selectfont 0.504280(17) & 0.504303 \\
\hline
1/2 & MPS~\cite{KoffelLewensteinTagliacozzo2012} & 0.623 &  & \approx0.242 & \approx0.58 &  \\
 & NQS~\cite{KimKimKim2024NQS} & 0.6253(14) & 1.00(1) & 0.245(2) & 0.508(4) & 0.5361(5) & 0.52287 \\
 & {\fontseries{b}\selectfont iMPS (this work)} & \fontseries{b}\selectfont 0.625979(2) & \fontseries{b}\selectfont 1.02(3) & \fontseries{b}\selectfont 0.2499(3) & \fontseries{b}\selectfont 0.499(5) & \fontseries{b}\selectfont 0.50433(6) & 0.504303 \\
\hline
1/4 & Gaussian~\cite{KaicherVodolaJaeger2023} & 0.5675(4) &  &  & \approx0.56 &  \\
 & {\fontseries{b}\selectfont iMPS (this work)} & \fontseries{b}\selectfont 0.570576(5) & \fontseries{b}\selectfont 1.000(16) & \fontseries{b}\selectfont 0.2506(13) & \fontseries{b}\selectfont 0.501(8) & \fontseries{b}\selectfont 0.50425(10) & 0.504303 \\
\end{tabular}
\end{ruledtabular}
\end{table*}

\begin{figure}[!t]
\includegraphics[width=\columnwidth]{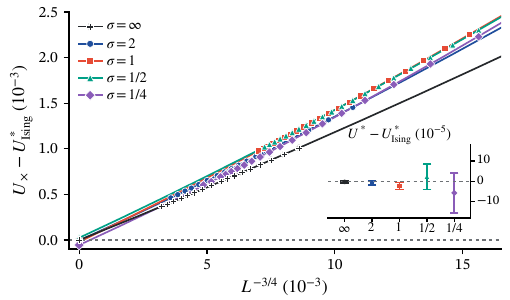}
\caption{Finite-size scaling of the cumulant crossing values.  Symbols show
$U_\times(L)-U^*_{\rm Ising}$ against $L^{-3/4}$, where $U_\times(L)$ is the
crossing value of the cumulants of intervals of $L$ and $2L$ sites,
extrapolated to $\chi\to\infty$ at fixed $L$.  Lines show
fits to Eq.~\eqref{eq:outer}, extended to $L\to\infty$.  The inset shows $U^*-U^*_{\rm Ising}$ with its
standard error at each $\sigma$.}
\label{fig:ustar}
\end{figure}

\paragraph{Ising criticality.}
We test whether the critical points at $\sigma=2$, $1$, $1/2$, and $1/4$
belong to the Ising universality class by examining four signatures of the
Ising CFT, namely the critical cumulant, the exponents $\eta$ and $\nu$, the
central charge, and the boundary conformal tower in the entanglement spectrum.
For all four values of $\sigma$, the critical cumulant $U^*$ obtained from the
fit of Eq.~\eqref{eq:outer} agrees with the exact value $U^*_{\rm Ising}$
within $\UstarDevMax$  (Fig.~\ref{fig:ustar} and End Matter).  These deviations are at most $\UstarNDMax$ standard errors, with standard errors between $\UstarErrRangeLo$ and $\UstarErrRangeHi$.   The exact
value $U^*_{\rm Ising}$ is not used in any of the fits.

\begin{figure}[!t]
\includegraphics[width=\columnwidth]{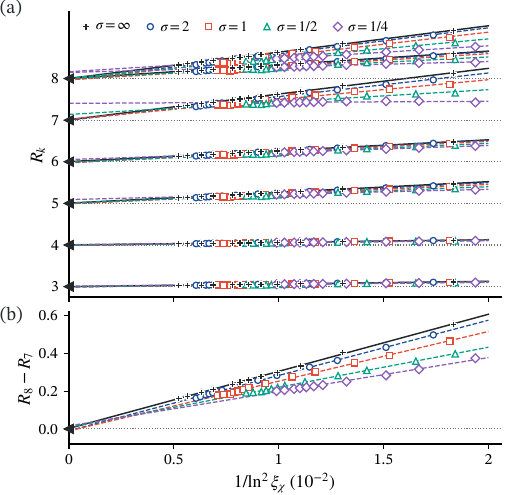}
\caption{Boundary conformal tower in the entanglement spectrum at
$\Gamma_c$.  (a)~Ratios $R_k$ of entanglement levels against $1/\ln^2\xi_\chi$, with
$\xi_\chi$ the order-parameter correlation length.  Open symbols
(long-range chains) and plus signs (nearest-neighbor chain at $\Gamma=1$) show
all data with $\chi\leq\TowerChiMaxLR$ and $\ln\xi_\chi\geq\LnXiMin$, and dashed
and solid lines show their respective linear extrapolations.  Arrows mark the
Ising boundary-CFT values $3$, $4$, $5$, $6$, $7$, and $8$.  (b)~Splitting
$R_8-R_7$ of the twofold-degenerate level at $8$, with symbols and lines as in
(a).  The arrow marks the Ising value $0$.}
\label{fig:tower}
\end{figure}

\begin{figure*}[!t]
\resizebox{\textwidth}{!}{\includegraphics{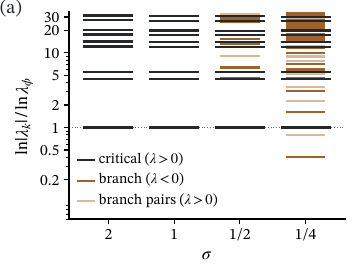}\hspace{1em}%
\includegraphics{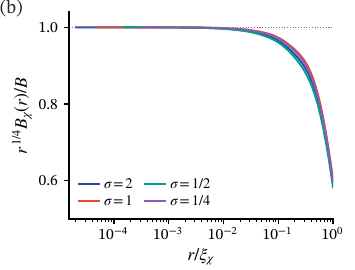}\hspace{1em}%
\includegraphics{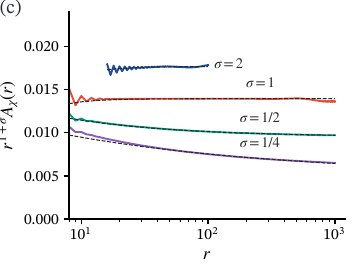}}
\caption{Transfer-matrix spectrum and spin correlations at $\Gamma_c$.
(a)~Transfer-matrix levels $-\ln|\lambda_k|$ in units of $-\ln\lambda_\phi$
for $\chi=\ChiTM$.
The leading eigenvalue is normalized to $\lambda_0=1$, and $\lambda_\phi$ is
the leading positive eigenvalue of the odd sector, which sets $\xi_\chi$.
Critical levels belong to positive eigenvalues and match a level at $\sigma=2$ in the
same symmetry sector.  Branch levels belong to negative eigenvalues of the uniform
mode.  Branch-pair levels are the other positive levels, mostly sums of
two branch levels.  The dotted line marks the level of $\xi_\chi$.
(b)~Critical part of Eq.~\eqref{eq:corr} for $\chi=\ChiCorr$.  The dotted line
marks the prediction for $\chi\to\infty$, $r^{1/4}B_\infty/B=1$.  (c)~Uniform
part for $\chi=\ChiCorr$.  Dashed lines show the fits
$A(1+b\,r^{-\sigma})$ of Eq.~\eqref{eq:corr}, and $A(1+b\,r^{-2})$ at
$\sigma=1$ (End Matter).
At $\sigma=2$, the uniform part is shown for $r\leq\CorrRmaxSigTwo$.}
\label{fig:twobranch}
\end{figure*}

The exponents $\eta$ and $\nu$ and the central charge $c$ lie within \ExpNDMaxWord{}
standard error of the Ising CFT values $1/4$, $1$, and $1/2$ (Table~\ref{tab:summary};
SM, Sec.~\textcolor{blue}{S4}).
We extract the anomalous dimension $\eta$ from the ratio $\langle M_{2L}^2\rangle/\langle M_L^2\rangle\to2^{2-\eta}$ at the crossings,
taking $\chi\to\infty$ at fixed $L$ before $L\to\infty$.  We determine the central charge $c$
from the scaling of the entanglement entropy $S$ of a half-infinite chain at
$\Gamma_c$, $S=(c/6)\ln\xi_\chi+{\rm const}$~\cite{CalabreseCardy2004,Tagliacozzo2008,Pollmann2009}.
Finally, we obtain $\nu$ from $\partial S/\partial\Gamma\propto\xi_\chi^{1/\nu}$ at
$\Gamma_c$.

Next, we show that the entanglement spectrum is consistent with the boundary
conformal tower of the Ising CFT for all four values of $\sigma$.  At finite
$\chi$, the entanglement Hamiltonian of a critical iMPS is described by a
boundary CFT on a strip of width $W\simeq\ln\xi_\chi$, and its levels form a conformal tower~\cite{Lauchli2013,Huang2024ConformalBoundaries}.  We take $W=\pi^2/g$~\cite{CardyTonni2016}, where
$g=e_1-e_0$ is the lowest gap between the levels $e_k$ of the entanglement
Hamiltonian.  For free boundary conditions, the ratios
$R_k\equiv(e_k-e_0)/g$ predicted by the Ising CFT are
$1,3,4,5,6,7,8,8,9,9$~\cite{Lauchli2013,CardyTonni2016} (SM, Sec.~\textcolor{blue}{S5}).  The correction from the leading irrelevant boundary operator, the stress tensor, cancels in the
ratios at first order~\cite{LiuShimizuUedaOshikawa2024}, so the ratios approach the CFT values as $1/\ln^2\xi_\chi$.  For the
nearest-neighbor chain, the ratios extrapolate to the CFT values within $\TowerNNDevMax$ up to $k=\TowerKMax$
[Fig.~\ref{fig:tower}(a)].  For all four values of $\sigma$, the ratios approach the
$\sigma=\infty$ data as $W$ grows and extrapolate to the CFT values within the
extrapolation uncertainties, which are dominated by the uncertainty in
$\Gamma_c$.  The
splitting of the twofold-degenerate level at $8$ also extrapolates to zero within its
uncertainty for all four values of $\sigma$ [Fig.~\ref{fig:tower}(b)].  Besides the ratios, the relative $\mathbb Z_2$ parities of the first
\ParityLevelsWord{} levels agree with those of the Ising tower for $\chi=\ParityChiMin$--$\ParityChiMax$ (SM, Sec.~\textcolor{blue}{S5}).

\paragraph{Coupling of the long-range tail.}
The stability of the Ising fixed point can be understood from the fact that the
long-range tail of the interaction couples to a gapped mode.  A ferromagnetic tail couples to the order parameter and can alter the criticality when it decays slowly enough~\cite{Sak1973}. In contrast, the Fourier transform of $J_r=(-1)^rr^{-(1+\sigma)}$ in the rotated frame is analytic at momentum $0$ (the critical mode) and singular only at momentum $\pi$. Momentum $\pi$ in the rotated frame corresponds to the uniform magnetization $m$ of the original frame, and we call its gapped excitations  the uniform mode.  By symmetry, $m$ couples to the critical sector only through even powers,
and the lowest coupling is $m^2\varepsilon$, where $\varepsilon$ is the energy density.
Integrating out $m$, whose propagator decays as $r^{-(1+\sigma)}$, connects two
energy densities by two propagators and thus induces an $\varepsilon\varepsilon$
interaction decaying as $r^{-2(1+\sigma)}$.  Since $\varepsilon$ has scaling
dimension $1$, this interaction has renormalization-group eigenvalue
$y=-(1+2\sigma)<0$ for all $\sigma>0$ and is therefore irrelevant (End Matter).
The resulting correction to the cumulant, $L^{-(1+2\sigma)}$, decays at least as fast as
$L^{-3/2}$, the highest-order correction to $U_\times(L)$ in
Eq.~\eqref{eq:outer}, for all values of $\sigma$ studied here.

To further substantiate this picture, we analyze the iMPS transfer-matrix
spectrum, which reveals distinct contributions from the critical and uniform
modes.  In the rotated frame, the levels $-\ln|\lambda/\lambda_0|$ of the
transfer-matrix eigenvalues $\lambda$ (with $\lambda_0$ the leading eigenvalue)
give inverse correlation lengths.  In a critical iMPS, the ratios of the lowest critical levels to the level of $\xi_\chi$ are asymptotically independent of $\chi$ and fixed by the self-congruent point of the critical theory~\cite{Schneider2025SelfCongruent}. The ratios of the lowest \NCritLevelsWord{} critical levels (positive eigenvalues matched to a level at $\sigma=2$ in the same symmetry sector) agree within $\TMCritAgreePct\%$ across all four values of $\sigma$ [Fig.~\ref{fig:twobranch}(a)].  The uniform mode appears as a branch of negative eigenvalues because the correlations of $m$ alternate in sign in the rotated frame (End Matter; SM, Sec.~\textcolor{blue}{S2}).  Together, these eigenvalues give a sum of exponentials that approximates the power-law tail of the correlations of $m$, and the longest of their correlation lengths grows with $\chi$.  At $\sigma=1/4$, this branch extends below the level of
$\xi_\chi$ and interleaves with the critical levels (SM,
Sec.~\textcolor{blue}{S6}).

The spin correlation function allows us to probe the critical mode and the
uniform mode separately.  In the original frame, the critical mode gives a
contribution that alternates in sign and decays with the Ising exponent $1/4$.
The uniform mode gives a smooth contribution that decays with the same
exponent as the interaction (End Matter).  We separate these critical and
uniform parts in the iMPS of bond dimension $\chi$ using a filter that
distinguishes momenta near $\pi$ from those near $0$ (SM, Sec.~\textcolor{blue}{S2}).  At $\Gamma_c$,
\begin{equation}
\begin{aligned}
\langle X_0X_r\rangle_\chi&=(-1)^rB_\chi(r)-A_\chi(r),\\
B_\infty(r)&=B\,r^{-1/4},\\
A_\infty(r)&=A\,r^{-(1+\sigma)}\bigl(1+b\,r^{-\sigma}\bigr),
\end{aligned}
\label{eq:corr}
\end{equation}
where $B_\infty$ and $A_\infty$ are the predictions for $\chi\to\infty$.  Both
exponents are fixed by theory, and the data determine only the amplitudes $A$, $B$,
and $b$.  The correction $b\,r^{-\sigma}$ comes from the cusp of the coupling in momentum
space and vanishes at $\sigma=1$, where the first correction is smaller than
the leading term by a factor $r^{-2}$ (End Matter).  For $\CorrRMin\leq r\leq\RCorrConst\,\xi_\chi$, $r^{1/4}B_\chi$ is
constant within $\CorrConstPct\%$.  At larger $r$, finite-$\chi$ effects set in,
and $r^{1/4}B_\chi/B$ collapses onto a single function of $r/\xi_\chi$ for all $\sigma$,
within $\CorrCollapsePct\%$ up to $r=\xi_\chi$ [Fig.~\ref{fig:twobranch}(b)].  The uniform part $A_\chi$ follows $A_\infty$
[Fig.~\ref{fig:twobranch}(c)], as expected for a gapped mode with
power-law couplings~\cite{DengPorrasCirac2005,HastingsKoma2006}.

\paragraph{Conclusion.}
We have shown that the critical point of the long-range antiferromagnetic transverse-field Ising
chain is described by the Ising CFT from $\sigma=2$ down to $\sigma=1/4$.  By
combining TMC and FSS with infinite boundary conditions, we determined the
critical fields with uncertainties up to \GammacOrdersWord{} orders of magnitude smaller
than previously reported.  We also obtained the critical Binder cumulant with high accuracy,
finding excellent agreement with the exact Ising CFT prediction.  While the long-range couplings shift the critical field,
they leave the universal quantities unchanged.  We explained this observation by
showing that the long-range tail couples to the gapped uniform magnetization
and induces an irrelevant interaction between energy densities.

Our results may also be tested in trapped-ion quantum simulators, which realize
antiferromagnetic couplings that decay approximately as $r^{-(1+\sigma)}$, with $1+\sigma$ tunable between $0$ and
$3$~\cite{PorrasCirac2004,Islam2013,Monroe2021}.  In a Kibble--Zurek experiment on such a
chain, the antiferromagnetic signal was too weak to extract the critical exponent~\cite{LiWuMeiEtAl2023}.
The Binder cumulant of an interval at the critical field provides an
alternative probe of universality that requires no exponent fit and can be
obtained from projective measurements of the spins in these simulators.
Finally, our method can be directly applied to other challenging problems,
including the long-range ferromagnetic Ising chain, where the precise boundary
between long-range and short-range criticality remains debated~\cite{Sak1973,LuijtenBlote2002,Picco2012,BlanchardPiccoRajabpour2013,AngeliniParisiRicciTersenghi2014,HoritaSuwaTodo2017,BehanRastelliRychkovZan2017,XiaoLiuFanDeng2025Sak}.

\begin{acknowledgments}
\paragraph{Acknowledgments.}
We thank Congjun Wu for helpful discussions.
This project has received funding from the European Research Council (ERC)
under the European Union's Horizon 2020 research and innovation programme
(grant agreement No.\ 101001604).
We acknowledge the EuroHPC Joint Undertaking for awarding access to LUMI-G
(Development Access, EHPC-DEV-2026D08-198) and Leonardo DCGP (Benchmark
Access, EHPC-BEN-2026B08-001).  This work was also carried out on the Dutch
national e-infrastructure with the support of SURF Cooperative.

\paragraph{Data availability.}
The data that support the findings of this article, together with the analysis
scripts, are openly available~\cite{DataZenodo}.

\paragraph{AI disclosure.}
Large language models (Claude Opus, GPT-Astra, and Gemini 4) assisted with coding, code
execution, testing, and editing of the manuscript text.  Q.~Y. reviewed the
output and tested the code.  All authors are responsible for the final
content.
\end{acknowledgments}

\bibliography{refs}

\begin{thebibliography}{74}%
\makeatletter
\providecommand \@ifxundefined [1]{%
 \@ifx{#1\undefined}
}%
\providecommand \@ifnum [1]{%
 \ifnum #1\expandafter \@firstoftwo
 \else \expandafter \@secondoftwo
 \fi
}%
\providecommand \@ifx [1]{%
 \ifx #1\expandafter \@firstoftwo
 \else \expandafter \@secondoftwo
 \fi
}%
\providecommand \natexlab [1]{#1}%
\providecommand \enquote  [1]{``#1''}%
\providecommand \bibnamefont  [1]{#1}%
\providecommand \bibfnamefont [1]{#1}%
\providecommand \citenamefont [1]{#1}%
\providecommand \href@noop [0]{\@secondoftwo}%
\providecommand \href [0]{\begingroup \@sanitize@url \@href}%
\providecommand \@href[1]{\@@startlink{#1}\@@href}%
\providecommand \@@href[1]{\endgroup#1\@@endlink}%
\providecommand \@sanitize@url [0]{\catcode `\\12\catcode `\$12\catcode
  `\&12\catcode `\#12\catcode `\^12\catcode `\_12\catcode `\%12\relax}%
\providecommand \@@startlink[1]{}%
\providecommand \@@endlink[0]{}%
\providecommand \url  [0]{\begingroup\@sanitize@url \@url }%
\providecommand \@url [1]{\endgroup\@href {#1}{\urlprefix }}%
\providecommand \urlprefix  [0]{URL }%
\providecommand \Eprint [0]{\href }%
\providecommand \doibase [0]{https://doi.org/}%
\providecommand \selectlanguage [0]{\@gobble}%
\providecommand \bibinfo  [0]{\@secondoftwo}%
\providecommand \bibfield  [0]{\@secondoftwo}%
\providecommand \translation [1]{[#1]}%
\providecommand \BibitemOpen [0]{}%
\providecommand \bibitemStop [0]{}%
\providecommand \bibitemNoStop [0]{.\EOS\space}%
\providecommand \EOS [0]{\spacefactor3000\relax}%
\providecommand \BibitemShut  [1]{\csname bibitem#1\endcsname}%
\let\auto@bib@innerbib\@empty
\bibitem [{\citenamefont {Defenu}\ \emph {et~al.}(2020)\citenamefont {Defenu},
  \citenamefont {Codello}, \citenamefont {Ruffo},\ and\ \citenamefont
  {Trombettoni}}]{DefenuCodelloRuffoTrombettoni2020}%
  \BibitemOpen
  \bibfield  {author} {\bibinfo {author} {\bibfnamefont {N.}~\bibnamefont
  {Defenu}}, \bibinfo {author} {\bibfnamefont {A.}~\bibnamefont {Codello}},
  \bibinfo {author} {\bibfnamefont {S.}~\bibnamefont {Ruffo}},\ and\ \bibinfo
  {author} {\bibfnamefont {A.}~\bibnamefont {Trombettoni}},\ }\bibfield
  {title} {\bibinfo {title} {Criticality of spin systems with weak long-range
  interactions},\ }\href {https://doi.org/10.1088/1751-8121/ab6a6c} {\bibfield
  {journal} {\bibinfo  {journal} {J. Phys. A: Math. Theor.}\ }\textbf {\bibinfo
  {volume} {53}},\ \bibinfo {pages} {143001} (\bibinfo {year}
  {2020})}\BibitemShut {NoStop}%
\bibitem [{\citenamefont {Defenu}\ \emph {et~al.}(2023)\citenamefont {Defenu},
  \citenamefont {Donner}, \citenamefont {Macr{\`i}}, \citenamefont {Pagano},
  \citenamefont {Ruffo},\ and\ \citenamefont {Trombettoni}}]{Defenu2023}%
  \BibitemOpen
  \bibfield  {author} {\bibinfo {author} {\bibfnamefont {N.}~\bibnamefont
  {Defenu}}, \bibinfo {author} {\bibfnamefont {T.}~\bibnamefont {Donner}},
  \bibinfo {author} {\bibfnamefont {T.}~\bibnamefont {Macr{\`i}}}, \bibinfo
  {author} {\bibfnamefont {G.}~\bibnamefont {Pagano}}, \bibinfo {author}
  {\bibfnamefont {S.}~\bibnamefont {Ruffo}},\ and\ \bibinfo {author}
  {\bibfnamefont {A.}~\bibnamefont {Trombettoni}},\ }\bibfield  {title}
  {\bibinfo {title} {Long-range interacting quantum systems},\ }\href
  {https://doi.org/10.1103/RevModPhys.95.035002} {\bibfield  {journal}
  {\bibinfo  {journal} {Rev. Mod. Phys.}\ }\textbf {\bibinfo {volume} {95}},\
  \bibinfo {pages} {035002} (\bibinfo {year} {2023})}\BibitemShut {NoStop}%
\bibitem [{\citenamefont {Paulos}\ \emph {et~al.}(2016)\citenamefont {Paulos},
  \citenamefont {Rychkov}, \citenamefont {van Rees},\ and\ \citenamefont
  {Zan}}]{PaulosRychkovVanReesZan2016}%
  \BibitemOpen
  \bibfield  {author} {\bibinfo {author} {\bibfnamefont {M.~F.}\ \bibnamefont
  {Paulos}}, \bibinfo {author} {\bibfnamefont {S.}~\bibnamefont {Rychkov}},
  \bibinfo {author} {\bibfnamefont {B.~C.}\ \bibnamefont {van Rees}},\ and\
  \bibinfo {author} {\bibfnamefont {B.}~\bibnamefont {Zan}},\ }\bibfield
  {title} {\bibinfo {title} {Conformal invariance in the long-range {Ising}
  model},\ }\href {https://doi.org/10.1016/j.nuclphysb.2015.10.018} {\bibfield
  {journal} {\bibinfo  {journal} {Nucl. Phys. B}\ }\textbf {\bibinfo {volume}
  {902}},\ \bibinfo {pages} {246} (\bibinfo {year} {2016})}\BibitemShut
  {NoStop}%
\bibitem [{\citenamefont {Behan}\ \emph {et~al.}(2024)\citenamefont {Behan},
  \citenamefont {Lauria}, \citenamefont {Nocchi},\ and\ \citenamefont {van
  Vliet}}]{BehanLauriaNocchiVanVliet2024}%
  \BibitemOpen
  \bibfield  {author} {\bibinfo {author} {\bibfnamefont {C.}~\bibnamefont
  {Behan}}, \bibinfo {author} {\bibfnamefont {E.}~\bibnamefont {Lauria}},
  \bibinfo {author} {\bibfnamefont {M.}~\bibnamefont {Nocchi}},\ and\ \bibinfo
  {author} {\bibfnamefont {P.}~\bibnamefont {van Vliet}},\ }\bibfield  {title}
  {\bibinfo {title} {Analytic and numerical bootstrap for the long-range
  {Ising} model},\ }\href {https://doi.org/10.1007/JHEP03(2024)136} {\bibfield
  {journal} {\bibinfo  {journal} {J. High Energy Phys.}\ }\textbf {\bibinfo
  {volume} {2024}}\bibinfo  {number} { (3)},\ \bibinfo {pages}
  {136}}\BibitemShut {NoStop}%
\bibitem [{\citenamefont {Fisher}\ \emph {et~al.}(1972)\citenamefont {Fisher},
  \citenamefont {Ma},\ and\ \citenamefont {Nickel}}]{FisherMaNickel1972}%
  \BibitemOpen
\bibfield  {number} {  }\bibfield  {author} {\bibinfo {author} {\bibfnamefont
  {M.~E.}\ \bibnamefont {Fisher}}, \bibinfo {author} {\bibfnamefont {S.-k.}\
  \bibnamefont {Ma}},\ and\ \bibinfo {author} {\bibfnamefont {B.~G.}\
  \bibnamefont {Nickel}},\ }\bibfield  {title} {\bibinfo {title} {Critical
  exponents for long-range interactions},\ }\href
  {https://doi.org/10.1103/PhysRevLett.29.917} {\bibfield  {journal} {\bibinfo
  {journal} {Phys. Rev. Lett.}\ }\textbf {\bibinfo {volume} {29}},\ \bibinfo
  {pages} {917} (\bibinfo {year} {1972})}\BibitemShut {NoStop}%
\bibitem [{\citenamefont {Dutta}\ and\ \citenamefont
  {Bhattacharjee}(2001)}]{DuttaBhattacharjee2001}%
  \BibitemOpen
  \bibfield  {author} {\bibinfo {author} {\bibfnamefont {A.}~\bibnamefont
  {Dutta}}\ and\ \bibinfo {author} {\bibfnamefont {J.~K.}\ \bibnamefont
  {Bhattacharjee}},\ }\bibfield  {title} {\bibinfo {title} {Phase transitions
  in the quantum {Ising} and rotor models with a long-range interaction},\
  }\href {https://doi.org/10.1103/PhysRevB.64.184106} {\bibfield  {journal}
  {\bibinfo  {journal} {Phys. Rev. B}\ }\textbf {\bibinfo {volume} {64}},\
  \bibinfo {pages} {184106} (\bibinfo {year} {2001})}\BibitemShut {NoStop}%
\bibitem [{\citenamefont {Maghrebi}\ \emph {et~al.}(2016)\citenamefont
  {Maghrebi}, \citenamefont {Gong}, \citenamefont {Foss-Feig},\ and\
  \citenamefont {Gorshkov}}]{MaghrebiGongFossFeigGorshkov2016}%
  \BibitemOpen
  \bibfield  {author} {\bibinfo {author} {\bibfnamefont {M.~F.}\ \bibnamefont
  {Maghrebi}}, \bibinfo {author} {\bibfnamefont {Z.-X.}\ \bibnamefont {Gong}},
  \bibinfo {author} {\bibfnamefont {M.}~\bibnamefont {Foss-Feig}},\ and\
  \bibinfo {author} {\bibfnamefont {A.~V.}\ \bibnamefont {Gorshkov}},\
  }\bibfield  {title} {\bibinfo {title} {Causality and quantum criticality in
  long-range lattice models},\ }\href
  {https://doi.org/10.1103/PhysRevB.93.125128} {\bibfield  {journal} {\bibinfo
  {journal} {Phys. Rev. B}\ }\textbf {\bibinfo {volume} {93}},\ \bibinfo
  {pages} {125128} (\bibinfo {year} {2016})}\BibitemShut {NoStop}%
\bibitem [{\citenamefont {Defenu}\ \emph {et~al.}(2017)\citenamefont {Defenu},
  \citenamefont {Trombettoni},\ and\ \citenamefont
  {Ruffo}}]{DefenuTrombettoniRuffo2017}%
  \BibitemOpen
  \bibfield  {author} {\bibinfo {author} {\bibfnamefont {N.}~\bibnamefont
  {Defenu}}, \bibinfo {author} {\bibfnamefont {A.}~\bibnamefont
  {Trombettoni}},\ and\ \bibinfo {author} {\bibfnamefont {S.}~\bibnamefont
  {Ruffo}},\ }\bibfield  {title} {\bibinfo {title} {Criticality and phase
  diagram of quantum long-range {$O(N)$} models},\ }\href
  {https://doi.org/10.1103/PhysRevB.96.104432} {\bibfield  {journal} {\bibinfo
  {journal} {Phys. Rev. B}\ }\textbf {\bibinfo {volume} {96}},\ \bibinfo
  {pages} {104432} (\bibinfo {year} {2017})}\BibitemShut {NoStop}%
\bibitem [{\citenamefont {Sak}(1973)}]{Sak1973}%
  \BibitemOpen
  \bibfield  {author} {\bibinfo {author} {\bibfnamefont {J.}~\bibnamefont
  {Sak}},\ }\bibfield  {title} {\bibinfo {title} {Recursion relations and fixed
  points for ferromagnets with long-range interactions},\ }\href
  {https://doi.org/10.1103/PhysRevB.8.281} {\bibfield  {journal} {\bibinfo
  {journal} {Phys. Rev. B}\ }\textbf {\bibinfo {volume} {8}},\ \bibinfo {pages}
  {281} (\bibinfo {year} {1973})}\BibitemShut {NoStop}%
\bibitem [{\citenamefont {Honkonen}\ and\ \citenamefont
  {Nalimov}(1989)}]{HonkonenNalimov1989}%
  \BibitemOpen
  \bibfield  {author} {\bibinfo {author} {\bibfnamefont {J.}~\bibnamefont
  {Honkonen}}\ and\ \bibinfo {author} {\bibfnamefont {M.~Y.}\ \bibnamefont
  {Nalimov}},\ }\bibfield  {title} {\bibinfo {title} {Crossover between field
  theories with short-range and long-range exchange or correlations},\ }\href
  {https://doi.org/10.1088/0305-4470/22/6/024} {\bibfield  {journal} {\bibinfo
  {journal} {J. Phys. A: Math. Gen.}\ }\textbf {\bibinfo {volume} {22}},\
  \bibinfo {pages} {751} (\bibinfo {year} {1989})}\BibitemShut {NoStop}%
\bibitem [{\citenamefont {Luijten}\ and\ \citenamefont
  {Bl{\"o}te}(2002)}]{LuijtenBlote2002}%
  \BibitemOpen
  \bibfield  {author} {\bibinfo {author} {\bibfnamefont {E.}~\bibnamefont
  {Luijten}}\ and\ \bibinfo {author} {\bibfnamefont {H.~W.~J.}\ \bibnamefont
  {Bl{\"o}te}},\ }\bibfield  {title} {\bibinfo {title} {Boundary between
  long-range and short-range critical behavior in systems with algebraic
  interactions},\ }\href {https://doi.org/10.1103/PhysRevLett.89.025703}
  {\bibfield  {journal} {\bibinfo  {journal} {Phys. Rev. Lett.}\ }\textbf
  {\bibinfo {volume} {89}},\ \bibinfo {pages} {025703} (\bibinfo {year}
  {2002})}\BibitemShut {NoStop}%
\bibitem [{\citenamefont {Picco}(2012)}]{Picco2012}%
  \BibitemOpen
  \bibfield  {author} {\bibinfo {author} {\bibfnamefont {M.}~\bibnamefont
  {Picco}},\ }\href {https://doi.org/10.48550/arXiv.1207.1018} {\bibinfo
  {title} {Critical behavior of the {Ising} model with long-range
  interactions}} (\bibinfo {year} {2012}),\ \Eprint
  {https://arxiv.org/abs/1207.1018} {arXiv:1207.1018 [cond-mat.stat-mech]}
  \BibitemShut {NoStop}%
\bibitem [{\citenamefont {Blanchard}\ \emph {et~al.}(2013)\citenamefont
  {Blanchard}, \citenamefont {Picco},\ and\ \citenamefont
  {Rajabpour}}]{BlanchardPiccoRajabpour2013}%
  \BibitemOpen
  \bibfield  {author} {\bibinfo {author} {\bibfnamefont {T.}~\bibnamefont
  {Blanchard}}, \bibinfo {author} {\bibfnamefont {M.}~\bibnamefont {Picco}},\
  and\ \bibinfo {author} {\bibfnamefont {M.~A.}\ \bibnamefont {Rajabpour}},\
  }\bibfield  {title} {\bibinfo {title} {Influence of long-range interactions
  on the critical behavior of the {Ising} model},\ }\href
  {https://doi.org/10.1209/0295-5075/101/56003} {\bibfield  {journal} {\bibinfo
   {journal} {Europhys. Lett.}\ }\textbf {\bibinfo {volume} {101}},\ \bibinfo
  {pages} {56003} (\bibinfo {year} {2013})}\BibitemShut {NoStop}%
\bibitem [{\citenamefont {Angelini}\ \emph {et~al.}(2014)\citenamefont
  {Angelini}, \citenamefont {Parisi},\ and\ \citenamefont
  {Ricci-Tersenghi}}]{AngeliniParisiRicciTersenghi2014}%
  \BibitemOpen
  \bibfield  {author} {\bibinfo {author} {\bibfnamefont {M.~C.}\ \bibnamefont
  {Angelini}}, \bibinfo {author} {\bibfnamefont {G.}~\bibnamefont {Parisi}},\
  and\ \bibinfo {author} {\bibfnamefont {F.}~\bibnamefont {Ricci-Tersenghi}},\
  }\bibfield  {title} {\bibinfo {title} {Relations between short-range and
  long-range {Ising} models},\ }\href
  {https://doi.org/10.1103/PhysRevE.89.062120} {\bibfield  {journal} {\bibinfo
  {journal} {Phys. Rev. E}\ }\textbf {\bibinfo {volume} {89}},\ \bibinfo
  {pages} {062120} (\bibinfo {year} {2014})}\BibitemShut {NoStop}%
\bibitem [{\citenamefont {Defenu}\ \emph {et~al.}(2015)\citenamefont {Defenu},
  \citenamefont {Trombettoni},\ and\ \citenamefont {Codello}}]{Defenu2015}%
  \BibitemOpen
  \bibfield  {author} {\bibinfo {author} {\bibfnamefont {N.}~\bibnamefont
  {Defenu}}, \bibinfo {author} {\bibfnamefont {A.}~\bibnamefont
  {Trombettoni}},\ and\ \bibinfo {author} {\bibfnamefont {A.}~\bibnamefont
  {Codello}},\ }\bibfield  {title} {\bibinfo {title} {Fixed-point structure and
  effective fractional dimensionality for {O(N)} models with long-range
  interactions},\ }\href {https://doi.org/10.1103/PhysRevE.92.052113}
  {\bibfield  {journal} {\bibinfo  {journal} {Phys. Rev. E}\ }\textbf {\bibinfo
  {volume} {92}},\ \bibinfo {pages} {052113} (\bibinfo {year}
  {2015})}\BibitemShut {NoStop}%
\bibitem [{\citenamefont {Behan}\ \emph {et~al.}(2017)\citenamefont {Behan},
  \citenamefont {Rastelli}, \citenamefont {Rychkov},\ and\ \citenamefont
  {Zan}}]{BehanRastelliRychkovZan2017}%
  \BibitemOpen
  \bibfield  {author} {\bibinfo {author} {\bibfnamefont {C.}~\bibnamefont
  {Behan}}, \bibinfo {author} {\bibfnamefont {L.}~\bibnamefont {Rastelli}},
  \bibinfo {author} {\bibfnamefont {S.}~\bibnamefont {Rychkov}},\ and\ \bibinfo
  {author} {\bibfnamefont {B.}~\bibnamefont {Zan}},\ }\bibfield  {title}
  {\bibinfo {title} {Long-range critical exponents near the short-range
  crossover},\ }\href {https://doi.org/10.1103/PhysRevLett.118.241601}
  {\bibfield  {journal} {\bibinfo  {journal} {Phys. Rev. Lett.}\ }\textbf
  {\bibinfo {volume} {118}},\ \bibinfo {pages} {241601} (\bibinfo {year}
  {2017})}\BibitemShut {NoStop}%
\bibitem [{\citenamefont {Horita}\ \emph {et~al.}(2017)\citenamefont {Horita},
  \citenamefont {Suwa},\ and\ \citenamefont {Todo}}]{HoritaSuwaTodo2017}%
  \BibitemOpen
  \bibfield  {author} {\bibinfo {author} {\bibfnamefont {T.}~\bibnamefont
  {Horita}}, \bibinfo {author} {\bibfnamefont {H.}~\bibnamefont {Suwa}},\ and\
  \bibinfo {author} {\bibfnamefont {S.}~\bibnamefont {Todo}},\ }\bibfield
  {title} {\bibinfo {title} {Upper and lower critical decay exponents of
  {Ising} ferromagnets with long-range interaction},\ }\href
  {https://doi.org/10.1103/PhysRevE.95.012143} {\bibfield  {journal} {\bibinfo
  {journal} {Phys. Rev. E}\ }\textbf {\bibinfo {volume} {95}},\ \bibinfo
  {pages} {012143} (\bibinfo {year} {2017})}\BibitemShut {NoStop}%
\bibitem [{\citenamefont {Xiao}\ \emph {et~al.}(2025)\citenamefont {Xiao},
  \citenamefont {Liu}, \citenamefont {Fan},\ and\ \citenamefont
  {Deng}}]{XiaoLiuFanDeng2025Sak}%
  \BibitemOpen
  \bibfield  {author} {\bibinfo {author} {\bibfnamefont {T.}~\bibnamefont
  {Xiao}}, \bibinfo {author} {\bibfnamefont {Z.}~\bibnamefont {Liu}}, \bibinfo
  {author} {\bibfnamefont {Z.}~\bibnamefont {Fan}},\ and\ \bibinfo {author}
  {\bibfnamefont {Y.}~\bibnamefont {Deng}},\ }\href
  {https://doi.org/10.48550/arXiv.2512.04805} {\bibinfo {title} {On {Sak}'s
  criterion for statistical models with long-range interaction}} (\bibinfo
  {year} {2025}),\ \Eprint {https://arxiv.org/abs/2512.04805} {arXiv:2512.04805
  [cond-mat.stat-mech]} \BibitemShut {NoStop}%
\bibitem [{\citenamefont {Li}\ \emph {et~al.}(2026)\citenamefont {Li},
  \citenamefont {Fan}, \citenamefont {Chen},\ and\ \citenamefont
  {Deng}}]{LiFanChenDeng2026LRQuantumCriticality}%
  \BibitemOpen
  \bibfield  {author} {\bibinfo {author} {\bibfnamefont {Z.}~\bibnamefont
  {Li}}, \bibinfo {author} {\bibfnamefont {Z.}~\bibnamefont {Fan}}, \bibinfo
  {author} {\bibfnamefont {K.}~\bibnamefont {Chen}},\ and\ \bibinfo {author}
  {\bibfnamefont {Y.}~\bibnamefont {Deng}},\ }\href
  {https://doi.org/10.48550/arXiv.2606.22407} {\bibinfo {title} {Perturbative
  renormalization and universality diagram for long-range quantum criticality}}
  (\bibinfo {year} {2026}),\ \Eprint {https://arxiv.org/abs/2606.22407}
  {arXiv:2606.22407 [cond-mat.stat-mech]} \BibitemShut {NoStop}%
\bibitem [{\citenamefont {Sun}(2017)}]{Sun2017AFMLRIsing}%
  \BibitemOpen
  \bibfield  {author} {\bibinfo {author} {\bibfnamefont {G.}~\bibnamefont
  {Sun}},\ }\bibfield  {title} {\bibinfo {title} {Fidelity susceptibility study
  of quantum long-range antiferromagnetic {Ising} chain},\ }\href
  {https://doi.org/10.1103/PhysRevA.96.043621} {\bibfield  {journal} {\bibinfo
  {journal} {Phys. Rev. A}\ }\textbf {\bibinfo {volume} {96}},\ \bibinfo
  {pages} {043621} (\bibinfo {year} {2017})}\BibitemShut {NoStop}%
\bibitem [{\citenamefont {Puebla}\ \emph {et~al.}(2019)\citenamefont {Puebla},
  \citenamefont {Marty},\ and\ \citenamefont {Plenio}}]{PueblaMartyPlenio2019}%
  \BibitemOpen
  \bibfield  {author} {\bibinfo {author} {\bibfnamefont {R.}~\bibnamefont
  {Puebla}}, \bibinfo {author} {\bibfnamefont {O.}~\bibnamefont {Marty}},\ and\
  \bibinfo {author} {\bibfnamefont {M.~B.}\ \bibnamefont {Plenio}},\ }\bibfield
   {title} {\bibinfo {title} {Quantum {Kibble-Zurek} physics in long-range
  transverse-field {Ising} models},\ }\href
  {https://doi.org/10.1103/PhysRevA.100.032115} {\bibfield  {journal} {\bibinfo
   {journal} {Phys. Rev. A}\ }\textbf {\bibinfo {volume} {100}},\ \bibinfo
  {pages} {032115} (\bibinfo {year} {2019})}\BibitemShut {NoStop}%
\bibitem [{\citenamefont {Koziol}\ \emph {et~al.}(2021)\citenamefont {Koziol},
  \citenamefont {Langheld}, \citenamefont {Kapfer},\ and\ \citenamefont
  {Schmidt}}]{Koziol2021}%
  \BibitemOpen
  \bibfield  {author} {\bibinfo {author} {\bibfnamefont {J.~A.}\ \bibnamefont
  {Koziol}}, \bibinfo {author} {\bibfnamefont {A.}~\bibnamefont {Langheld}},
  \bibinfo {author} {\bibfnamefont {S.~C.}\ \bibnamefont {Kapfer}},\ and\
  \bibinfo {author} {\bibfnamefont {K.~P.}\ \bibnamefont {Schmidt}},\
  }\bibfield  {title} {\bibinfo {title} {Quantum-critical properties of the
  long-range transverse-field {Ising} model from quantum {Monte Carlo}
  simulations},\ }\href {https://doi.org/10.1103/PhysRevB.103.245135}
  {\bibfield  {journal} {\bibinfo  {journal} {Phys. Rev. B}\ }\textbf {\bibinfo
  {volume} {103}},\ \bibinfo {pages} {245135} (\bibinfo {year}
  {2021})}\BibitemShut {NoStop}%
\bibitem [{\citenamefont {Belavin}\ \emph {et~al.}(1984)\citenamefont
  {Belavin}, \citenamefont {Polyakov},\ and\ \citenamefont
  {Zamolodchikov}}]{BelavinPolyakovZamolodchikov1984}%
  \BibitemOpen
  \bibfield  {author} {\bibinfo {author} {\bibfnamefont {A.~A.}\ \bibnamefont
  {Belavin}}, \bibinfo {author} {\bibfnamefont {A.~M.}\ \bibnamefont
  {Polyakov}},\ and\ \bibinfo {author} {\bibfnamefont {A.~B.}\ \bibnamefont
  {Zamolodchikov}},\ }\bibfield  {title} {\bibinfo {title} {Infinite conformal
  symmetry in two-dimensional quantum field theory},\ }\href
  {https://doi.org/10.1016/0550-3213(84)90052-X} {\bibfield  {journal}
  {\bibinfo  {journal} {Nucl. Phys. B}\ }\textbf {\bibinfo {volume} {241}},\
  \bibinfo {pages} {333} (\bibinfo {year} {1984})}\BibitemShut {NoStop}%
\bibitem [{\citenamefont {Koffel}\ \emph {et~al.}(2012)\citenamefont {Koffel},
  \citenamefont {Lewenstein},\ and\ \citenamefont
  {Tagliacozzo}}]{KoffelLewensteinTagliacozzo2012}%
  \BibitemOpen
  \bibfield  {author} {\bibinfo {author} {\bibfnamefont {T.}~\bibnamefont
  {Koffel}}, \bibinfo {author} {\bibfnamefont {M.}~\bibnamefont {Lewenstein}},\
  and\ \bibinfo {author} {\bibfnamefont {L.}~\bibnamefont {Tagliacozzo}},\
  }\bibfield  {title} {\bibinfo {title} {Entanglement entropy for the
  long-range {Ising} chain in a transverse field},\ }\href
  {https://doi.org/10.1103/PhysRevLett.109.267203} {\bibfield  {journal}
  {\bibinfo  {journal} {Phys. Rev. Lett.}\ }\textbf {\bibinfo {volume} {109}},\
  \bibinfo {pages} {267203} (\bibinfo {year} {2012})}\BibitemShut {NoStop}%
\bibitem [{\citenamefont {Kaicher}\ \emph {et~al.}(2023)\citenamefont
  {Kaicher}, \citenamefont {Vodola},\ and\ \citenamefont
  {J{\"a}ger}}]{KaicherVodolaJaeger2023}%
  \BibitemOpen
  \bibfield  {author} {\bibinfo {author} {\bibfnamefont {M.~P.}\ \bibnamefont
  {Kaicher}}, \bibinfo {author} {\bibfnamefont {D.}~\bibnamefont {Vodola}},\
  and\ \bibinfo {author} {\bibfnamefont {S.~B.}\ \bibnamefont {J{\"a}ger}},\
  }\bibfield  {title} {\bibinfo {title} {Mean-field treatment of the long-range
  transverse field {Ising} model with fermionic {Gaussian} states},\ }\href
  {https://doi.org/10.1103/PhysRevB.107.165144} {\bibfield  {journal} {\bibinfo
   {journal} {Phys. Rev. B}\ }\textbf {\bibinfo {volume} {107}},\ \bibinfo
  {pages} {165144} (\bibinfo {year} {2023})}\BibitemShut {NoStop}%
\bibitem [{\citenamefont {Kim}\ \emph {et~al.}(2024)\citenamefont {Kim},
  \citenamefont {Kim},\ and\ \citenamefont {Kim}}]{KimKimKim2024NQS}%
  \BibitemOpen
  \bibfield  {author} {\bibinfo {author} {\bibfnamefont {J.}~\bibnamefont
  {Kim}}, \bibinfo {author} {\bibfnamefont {D.}~\bibnamefont {Kim}},\ and\
  \bibinfo {author} {\bibfnamefont {D.-H.}\ \bibnamefont {Kim}},\ }\bibfield
  {title} {\bibinfo {title} {Neural-network quantum-state study of the
  long-range antiferromagnetic {Ising} chain},\ }\href
  {https://doi.org/10.1103/PhysRevE.109.064123} {\bibfield  {journal} {\bibinfo
   {journal} {Phys. Rev. E}\ }\textbf {\bibinfo {volume} {109}},\ \bibinfo
  {pages} {064123} (\bibinfo {year} {2024})}\BibitemShut {NoStop}%
\bibitem [{\citenamefont
  {Binder}(1981{\natexlab{a}})}]{Binder1981BlockDistribution}%
  \BibitemOpen
  \bibfield  {author} {\bibinfo {author} {\bibfnamefont {K.}~\bibnamefont
  {Binder}},\ }\bibfield  {title} {\bibinfo {title} {Finite size scaling
  analysis of {Ising} model block distribution functions},\ }\href
  {https://doi.org/10.1007/BF01293604} {\bibfield  {journal} {\bibinfo
  {journal} {Z. Phys. B}\ }\textbf {\bibinfo {volume} {43}},\ \bibinfo {pages}
  {119} (\bibinfo {year} {1981}{\natexlab{a}})}\BibitemShut {NoStop}%
\bibitem [{\citenamefont {Privman}\ and\ \citenamefont
  {Fisher}(1984)}]{PrivmanFisher1984}%
  \BibitemOpen
  \bibfield  {author} {\bibinfo {author} {\bibfnamefont {V.}~\bibnamefont
  {Privman}}\ and\ \bibinfo {author} {\bibfnamefont {M.~E.}\ \bibnamefont
  {Fisher}},\ }\bibfield  {title} {\bibinfo {title} {Universal critical
  amplitudes in finite-size scaling},\ }\href
  {https://doi.org/10.1103/PhysRevB.30.322} {\bibfield  {journal} {\bibinfo
  {journal} {Phys. Rev. B}\ }\textbf {\bibinfo {volume} {30}},\ \bibinfo
  {pages} {322} (\bibinfo {year} {1984})}\BibitemShut {NoStop}%
\bibitem [{\citenamefont {Bl{\"o}te}\ \emph {et~al.}(1986)\citenamefont
  {Bl{\"o}te}, \citenamefont {Cardy},\ and\ \citenamefont
  {Nightingale}}]{BloteCardyNightingale1986}%
  \BibitemOpen
  \bibfield  {author} {\bibinfo {author} {\bibfnamefont {H.~W.~J.}\
  \bibnamefont {Bl{\"o}te}}, \bibinfo {author} {\bibfnamefont {J.~L.}\
  \bibnamefont {Cardy}},\ and\ \bibinfo {author} {\bibfnamefont {M.~P.}\
  \bibnamefont {Nightingale}},\ }\bibfield  {title} {\bibinfo {title}
  {Conformal invariance, the central charge, and universal finite-size
  amplitudes at criticality},\ }\href
  {https://doi.org/10.1103/PhysRevLett.56.742} {\bibfield  {journal} {\bibinfo
  {journal} {Phys. Rev. Lett.}\ }\textbf {\bibinfo {volume} {56}},\ \bibinfo
  {pages} {742} (\bibinfo {year} {1986})}\BibitemShut {NoStop}%
\bibitem [{\citenamefont {Kamieniarz}\ and\ \citenamefont
  {Bl{\"o}te}(1993)}]{KamieniarzBlote1993}%
  \BibitemOpen
  \bibfield  {author} {\bibinfo {author} {\bibfnamefont {G.}~\bibnamefont
  {Kamieniarz}}\ and\ \bibinfo {author} {\bibfnamefont {H.~W.~J.}\ \bibnamefont
  {Bl{\"o}te}},\ }\bibfield  {title} {\bibinfo {title} {Universal ratio of
  magnetization moments in two-dimensional {Ising} models},\ }\href
  {https://doi.org/10.1088/0305-4470/26/2/009} {\bibfield  {journal} {\bibinfo
  {journal} {J. Phys. A: Math. Gen.}\ }\textbf {\bibinfo {volume} {26}},\
  \bibinfo {pages} {201} (\bibinfo {year} {1993})}\BibitemShut {NoStop}%
\bibitem [{\citenamefont {Salas}\ and\ \citenamefont
  {Sokal}(2000)}]{SalasSokal2000}%
  \BibitemOpen
  \bibfield  {author} {\bibinfo {author} {\bibfnamefont {J.}~\bibnamefont
  {Salas}}\ and\ \bibinfo {author} {\bibfnamefont {A.~D.}\ \bibnamefont
  {Sokal}},\ }\bibfield  {title} {\bibinfo {title} {Universal amplitude ratios
  in the critical two-dimensional {Ising} model on a torus},\ }\href
  {https://doi.org/10.1023/A:1018611122166} {\bibfield  {journal} {\bibinfo
  {journal} {J. Stat. Phys.}\ }\textbf {\bibinfo {volume} {98}},\ \bibinfo
  {pages} {551} (\bibinfo {year} {2000})}\BibitemShut {NoStop}%
\bibitem [{\citenamefont {Selke}(2007)}]{Selke2007CriticalBinder}%
  \BibitemOpen
  \bibfield  {author} {\bibinfo {author} {\bibfnamefont {W.}~\bibnamefont
  {Selke}},\ }\bibfield  {title} {\bibinfo {title} {The critical {Binder}
  cumulant for isotropic {Ising} models on square and triangular lattices},\
  }\href {https://doi.org/10.1088/1742-5468/2007/04/P04008} {\bibfield
  {journal} {\bibinfo  {journal} {J. Stat. Mech.}\ }\textbf {\bibinfo {volume}
  {2007}},\ \bibinfo {pages} {P04008} (\bibinfo {year} {2007})}\BibitemShut
  {NoStop}%
\bibitem [{\citenamefont {Fannes}\ \emph {et~al.}(1992)\citenamefont {Fannes},
  \citenamefont {Nachtergaele},\ and\ \citenamefont
  {Werner}}]{FannesNachtergaeleWerner1992}%
  \BibitemOpen
  \bibfield  {author} {\bibinfo {author} {\bibfnamefont {M.}~\bibnamefont
  {Fannes}}, \bibinfo {author} {\bibfnamefont {B.}~\bibnamefont
  {Nachtergaele}},\ and\ \bibinfo {author} {\bibfnamefont {R.~F.}\ \bibnamefont
  {Werner}},\ }\bibfield  {title} {\bibinfo {title} {Finitely correlated states
  on quantum spin chains},\ }\href {https://doi.org/10.1007/BF02099178}
  {\bibfield  {journal} {\bibinfo  {journal} {Commun. Math. Phys.}\ }\textbf
  {\bibinfo {volume} {144}},\ \bibinfo {pages} {443} (\bibinfo {year}
  {1992})}\BibitemShut {NoStop}%
\bibitem [{\citenamefont {{\"O}stlund}\ and\ \citenamefont
  {Rommer}(1995)}]{OstlundRommer1995}%
  \BibitemOpen
  \bibfield  {author} {\bibinfo {author} {\bibfnamefont {S.}~\bibnamefont
  {{\"O}stlund}}\ and\ \bibinfo {author} {\bibfnamefont {S.}~\bibnamefont
  {Rommer}},\ }\bibfield  {title} {\bibinfo {title} {Thermodynamic limit of
  density matrix renormalization},\ }\href
  {https://doi.org/10.1103/PhysRevLett.75.3537} {\bibfield  {journal} {\bibinfo
   {journal} {Phys. Rev. Lett.}\ }\textbf {\bibinfo {volume} {75}},\ \bibinfo
  {pages} {3537} (\bibinfo {year} {1995})}\BibitemShut {NoStop}%
\bibitem [{\citenamefont {Vidal}(2007)}]{Vidal2007}%
  \BibitemOpen
  \bibfield  {author} {\bibinfo {author} {\bibfnamefont {G.}~\bibnamefont
  {Vidal}},\ }\bibfield  {title} {\bibinfo {title} {Classical simulation of
  infinite-size quantum lattice systems in one spatial dimension},\ }\href
  {https://doi.org/10.1103/PhysRevLett.98.070201} {\bibfield  {journal}
  {\bibinfo  {journal} {Phys. Rev. Lett.}\ }\textbf {\bibinfo {volume} {98}},\
  \bibinfo {pages} {070201} (\bibinfo {year} {2007})}\BibitemShut {NoStop}%
\bibitem [{\citenamefont {McCulloch}(2008)}]{McCulloch2008}%
  \BibitemOpen
  \bibfield  {author} {\bibinfo {author} {\bibfnamefont {I.~P.}\ \bibnamefont
  {McCulloch}},\ }\href {https://doi.org/10.48550/arXiv.0804.2509} {\bibinfo
  {title} {Infinite size density matrix renormalization group, revisited}}
  (\bibinfo {year} {2008}),\ \Eprint {https://arxiv.org/abs/0804.2509}
  {arXiv:0804.2509 [cond-mat.str-el]} \BibitemShut {NoStop}%
\bibitem [{\citenamefont {Crosswhite}\ \emph {et~al.}(2008)\citenamefont
  {Crosswhite}, \citenamefont {Doherty},\ and\ \citenamefont
  {Vidal}}]{Crosswhite2008}%
  \BibitemOpen
  \bibfield  {author} {\bibinfo {author} {\bibfnamefont {G.~M.}\ \bibnamefont
  {Crosswhite}}, \bibinfo {author} {\bibfnamefont {A.~C.}\ \bibnamefont
  {Doherty}},\ and\ \bibinfo {author} {\bibfnamefont {G.}~\bibnamefont
  {Vidal}},\ }\bibfield  {title} {\bibinfo {title} {Applying matrix product
  operators to model systems with long-range interactions},\ }\href
  {https://doi.org/10.1103/PhysRevB.78.035116} {\bibfield  {journal} {\bibinfo
  {journal} {Phys. Rev. B}\ }\textbf {\bibinfo {volume} {78}},\ \bibinfo
  {pages} {035116} (\bibinfo {year} {2008})}\BibitemShut {NoStop}%
\bibitem [{\citenamefont {Pirvu}\ \emph {et~al.}(2010)\citenamefont {Pirvu},
  \citenamefont {Murg}, \citenamefont {Cirac},\ and\ \citenamefont
  {Verstraete}}]{Pirvu2010}%
  \BibitemOpen
  \bibfield  {author} {\bibinfo {author} {\bibfnamefont {B.}~\bibnamefont
  {Pirvu}}, \bibinfo {author} {\bibfnamefont {V.}~\bibnamefont {Murg}},
  \bibinfo {author} {\bibfnamefont {J.~I.}\ \bibnamefont {Cirac}},\ and\
  \bibinfo {author} {\bibfnamefont {F.}~\bibnamefont {Verstraete}},\ }\bibfield
   {title} {\bibinfo {title} {Matrix product operator representations},\ }\href
  {https://doi.org/10.1088/1367-2630/12/2/025012} {\bibfield  {journal}
  {\bibinfo  {journal} {New J. Phys.}\ }\textbf {\bibinfo {volume} {12}},\
  \bibinfo {pages} {025012} (\bibinfo {year} {2010})}\BibitemShut {NoStop}%
\bibitem [{\citenamefont {Zaletel}\ \emph {et~al.}(2015)\citenamefont
  {Zaletel}, \citenamefont {Mong}, \citenamefont {Karrasch}, \citenamefont
  {Moore},\ and\ \citenamefont {Pollmann}}]{Zaletel2015}%
  \BibitemOpen
  \bibfield  {author} {\bibinfo {author} {\bibfnamefont {M.~P.}\ \bibnamefont
  {Zaletel}}, \bibinfo {author} {\bibfnamefont {R.~S.~K.}\ \bibnamefont
  {Mong}}, \bibinfo {author} {\bibfnamefont {C.}~\bibnamefont {Karrasch}},
  \bibinfo {author} {\bibfnamefont {J.~E.}\ \bibnamefont {Moore}},\ and\
  \bibinfo {author} {\bibfnamefont {F.}~\bibnamefont {Pollmann}},\ }\bibfield
  {title} {\bibinfo {title} {Time-evolving a matrix product state with
  long-ranged interactions},\ }\href
  {https://doi.org/10.1103/PhysRevB.91.165112} {\bibfield  {journal} {\bibinfo
  {journal} {Phys. Rev. B}\ }\textbf {\bibinfo {volume} {91}},\ \bibinfo
  {pages} {165112} (\bibinfo {year} {2015})}\BibitemShut {NoStop}%
\bibitem [{\citenamefont {Tagliacozzo}\ \emph {et~al.}(2008)\citenamefont
  {Tagliacozzo}, \citenamefont {de~Oliveira}, \citenamefont {Iblisdir},\ and\
  \citenamefont {Latorre}}]{Tagliacozzo2008}%
  \BibitemOpen
  \bibfield  {author} {\bibinfo {author} {\bibfnamefont {L.}~\bibnamefont
  {Tagliacozzo}}, \bibinfo {author} {\bibfnamefont {T.~R.}\ \bibnamefont
  {de~Oliveira}}, \bibinfo {author} {\bibfnamefont {S.}~\bibnamefont
  {Iblisdir}},\ and\ \bibinfo {author} {\bibfnamefont {J.~I.}\ \bibnamefont
  {Latorre}},\ }\bibfield  {title} {\bibinfo {title} {Scaling of entanglement
  support for matrix product states},\ }\href
  {https://doi.org/10.1103/PhysRevB.78.024410} {\bibfield  {journal} {\bibinfo
  {journal} {Phys. Rev. B}\ }\textbf {\bibinfo {volume} {78}},\ \bibinfo
  {pages} {024410} (\bibinfo {year} {2008})}\BibitemShut {NoStop}%
\bibitem [{\citenamefont {Pollmann}\ \emph {et~al.}(2009)\citenamefont
  {Pollmann}, \citenamefont {Mukerjee}, \citenamefont {Turner},\ and\
  \citenamefont {Moore}}]{Pollmann2009}%
  \BibitemOpen
  \bibfield  {author} {\bibinfo {author} {\bibfnamefont {F.}~\bibnamefont
  {Pollmann}}, \bibinfo {author} {\bibfnamefont {S.}~\bibnamefont {Mukerjee}},
  \bibinfo {author} {\bibfnamefont {A.~M.}\ \bibnamefont {Turner}},\ and\
  \bibinfo {author} {\bibfnamefont {J.~E.}\ \bibnamefont {Moore}},\ }\bibfield
  {title} {\bibinfo {title} {Theory of finite-entanglement scaling at
  one-dimensional quantum critical points},\ }\href
  {https://doi.org/10.1103/PhysRevLett.102.255701} {\bibfield  {journal}
  {\bibinfo  {journal} {Phys. Rev. Lett.}\ }\textbf {\bibinfo {volume} {102}},\
  \bibinfo {pages} {255701} (\bibinfo {year} {2009})}\BibitemShut {NoStop}%
\bibitem [{\citenamefont {Pirvu}\ \emph {et~al.}(2012)\citenamefont {Pirvu},
  \citenamefont {Vidal}, \citenamefont {Verstraete},\ and\ \citenamefont
  {Tagliacozzo}}]{Pirvu2012}%
  \BibitemOpen
  \bibfield  {author} {\bibinfo {author} {\bibfnamefont {B.}~\bibnamefont
  {Pirvu}}, \bibinfo {author} {\bibfnamefont {G.}~\bibnamefont {Vidal}},
  \bibinfo {author} {\bibfnamefont {F.}~\bibnamefont {Verstraete}},\ and\
  \bibinfo {author} {\bibfnamefont {L.}~\bibnamefont {Tagliacozzo}},\
  }\bibfield  {title} {\bibinfo {title} {Matrix product states for critical
  spin chains: finite-size versus finite-entanglement scaling},\ }\href
  {https://doi.org/10.1103/PhysRevB.86.075117} {\bibfield  {journal} {\bibinfo
  {journal} {Phys. Rev. B}\ }\textbf {\bibinfo {volume} {86}},\ \bibinfo
  {pages} {075117} (\bibinfo {year} {2012})}\BibitemShut {NoStop}%
\bibitem [{\citenamefont {Stojevic}\ \emph {et~al.}(2015)\citenamefont
  {Stojevic}, \citenamefont {Haegeman}, \citenamefont {McCulloch},
  \citenamefont {Tagliacozzo},\ and\ \citenamefont
  {Verstraete}}]{Stojevic2015}%
  \BibitemOpen
  \bibfield  {author} {\bibinfo {author} {\bibfnamefont {V.}~\bibnamefont
  {Stojevic}}, \bibinfo {author} {\bibfnamefont {J.}~\bibnamefont {Haegeman}},
  \bibinfo {author} {\bibfnamefont {I.~P.}\ \bibnamefont {McCulloch}}, \bibinfo
  {author} {\bibfnamefont {L.}~\bibnamefont {Tagliacozzo}},\ and\ \bibinfo
  {author} {\bibfnamefont {F.}~\bibnamefont {Verstraete}},\ }\bibfield  {title}
  {\bibinfo {title} {Conformal data from finite entanglement scaling},\ }\href
  {https://doi.org/10.1103/PhysRevB.91.035120} {\bibfield  {journal} {\bibinfo
  {journal} {Phys. Rev. B}\ }\textbf {\bibinfo {volume} {91}},\ \bibinfo
  {pages} {035120} (\bibinfo {year} {2015})}\BibitemShut {NoStop}%
\bibitem [{\citenamefont {Vanhecke}\ \emph {et~al.}(2019)\citenamefont
  {Vanhecke}, \citenamefont {Haegeman}, \citenamefont {Van~Acoleyen},
  \citenamefont {Vanderstraeten},\ and\ \citenamefont
  {Verstraete}}]{Vanhecke2019ScalingHypothesis}%
  \BibitemOpen
  \bibfield  {author} {\bibinfo {author} {\bibfnamefont {B.}~\bibnamefont
  {Vanhecke}}, \bibinfo {author} {\bibfnamefont {J.}~\bibnamefont {Haegeman}},
  \bibinfo {author} {\bibfnamefont {K.}~\bibnamefont {Van~Acoleyen}}, \bibinfo
  {author} {\bibfnamefont {L.}~\bibnamefont {Vanderstraeten}},\ and\ \bibinfo
  {author} {\bibfnamefont {F.}~\bibnamefont {Verstraete}},\ }\bibfield  {title}
  {\bibinfo {title} {Scaling hypothesis for matrix product states},\ }\href
  {https://doi.org/10.1103/PhysRevLett.123.250604} {\bibfield  {journal}
  {\bibinfo  {journal} {Phys. Rev. Lett.}\ }\textbf {\bibinfo {volume} {123}},\
  \bibinfo {pages} {250604} (\bibinfo {year} {2019})}\BibitemShut {NoStop}%
\bibitem [{\citenamefont {West}\ \emph {et~al.}(2015)\citenamefont {West},
  \citenamefont {Garcia-Saez},\ and\ \citenamefont
  {Wei}}]{WestGarciaSaezWei2015}%
  \BibitemOpen
  \bibfield  {author} {\bibinfo {author} {\bibfnamefont {C.~G.}\ \bibnamefont
  {West}}, \bibinfo {author} {\bibfnamefont {A.}~\bibnamefont {Garcia-Saez}},\
  and\ \bibinfo {author} {\bibfnamefont {T.-C.}\ \bibnamefont {Wei}},\
  }\bibfield  {title} {\bibinfo {title} {Efficient evaluation of high-order
  moments and cumulants in tensor network states},\ }\href
  {https://doi.org/10.1103/PhysRevB.92.115103} {\bibfield  {journal} {\bibinfo
  {journal} {Phys. Rev. B}\ }\textbf {\bibinfo {volume} {92}},\ \bibinfo
  {pages} {115103} (\bibinfo {year} {2015})}\BibitemShut {NoStop}%
\bibitem [{\citenamefont {Pillay}\ and\ \citenamefont
  {McCulloch}(2019)}]{PillayMcCulloch2019Cumulants}%
  \BibitemOpen
  \bibfield  {author} {\bibinfo {author} {\bibfnamefont {J.~C.}\ \bibnamefont
  {Pillay}}\ and\ \bibinfo {author} {\bibfnamefont {I.~P.}\ \bibnamefont
  {McCulloch}},\ }\bibfield  {title} {\bibinfo {title} {Cumulants and scaling
  functions of infinite matrix product states},\ }\href
  {https://doi.org/10.1103/PhysRevB.100.235140} {\bibfield  {journal} {\bibinfo
   {journal} {Phys. Rev. B}\ }\textbf {\bibinfo {volume} {100}},\ \bibinfo
  {pages} {235140} (\bibinfo {year} {2019})}\BibitemShut {NoStop}%
\bibitem [{\citenamefont
  {Yang}(2026{\natexlab{a}})}]{Yang2026TransferMatrixFunctions}%
  \BibitemOpen
  \bibfield  {author} {\bibinfo {author} {\bibfnamefont {Q.}~\bibnamefont
  {Yang}},\ }\href {https://doi.org/10.48550/arXiv.2606.20522} {\bibinfo
  {title} {Transfer-matrix functions for algebraically decaying interactions in
  variational infinite matrix product states}} (\bibinfo {year}
  {2026}{\natexlab{a}}),\ \Eprint {https://arxiv.org/abs/2606.20522}
  {arXiv:2606.20522 [cond-mat.str-el]} \BibitemShut {NoStop}%
\bibitem [{\citenamefont {Yang}\ and\ \citenamefont
  {Corboz}(2026)}]{YangCorboz2026}%
  \BibitemOpen
  \bibfield  {author} {\bibinfo {author} {\bibfnamefont {Q.}~\bibnamefont
  {Yang}}\ and\ \bibinfo {author} {\bibfnamefont {P.}~\bibnamefont {Corboz}},\
  }\href {https://doi.org/10.48550/arXiv.2611.18427} {\bibinfo {title}
  {Transfer-matrix calculus for infinite matrix product states}} (\bibinfo
  {year} {2026}),\ \Eprint {https://arxiv.org/abs/2611.18427} {arXiv:2611.18427
  [cond-mat.str-el]} \BibitemShut {NoStop}%
\bibitem [{\citenamefont {Fisher}\ and\ \citenamefont
  {Barber}(1972)}]{FisherBarber1972}%
  \BibitemOpen
  \bibfield  {author} {\bibinfo {author} {\bibfnamefont {M.~E.}\ \bibnamefont
  {Fisher}}\ and\ \bibinfo {author} {\bibfnamefont {M.~N.}\ \bibnamefont
  {Barber}},\ }\bibfield  {title} {\bibinfo {title} {Scaling theory for
  finite-size effects in the critical region},\ }\href
  {https://doi.org/10.1103/PhysRevLett.28.1516} {\bibfield  {journal} {\bibinfo
   {journal} {Phys. Rev. Lett.}\ }\textbf {\bibinfo {volume} {28}},\ \bibinfo
  {pages} {1516} (\bibinfo {year} {1972})}\BibitemShut {NoStop}%
\bibitem [{\citenamefont {Phien}\ \emph {et~al.}(2012)\citenamefont {Phien},
  \citenamefont {Vidal},\ and\ \citenamefont
  {McCulloch}}]{PhienVidalMcCulloch2012IBC}%
  \BibitemOpen
  \bibfield  {author} {\bibinfo {author} {\bibfnamefont {H.~N.}\ \bibnamefont
  {Phien}}, \bibinfo {author} {\bibfnamefont {G.}~\bibnamefont {Vidal}},\ and\
  \bibinfo {author} {\bibfnamefont {I.~P.}\ \bibnamefont {McCulloch}},\
  }\bibfield  {title} {\bibinfo {title} {Infinite boundary conditions for
  matrix product state calculations},\ }\href
  {https://doi.org/10.1103/PhysRevB.86.245107} {\bibfield  {journal} {\bibinfo
  {journal} {Phys. Rev. B}\ }\textbf {\bibinfo {volume} {86}},\ \bibinfo
  {pages} {245107} (\bibinfo {year} {2012})}\BibitemShut {NoStop}%
\bibitem [{SM()}]{SM}%
  \BibitemOpen
  \href@noop {} {}\bibinfo {note} {See Supplemental Material at [URL will be
  inserted by publisher] for the exact critical cumulant of an interval in the
  Ising CFT, the states and the moment recursion, the extrapolation of the
  critical cumulant with its error and the nearest-neighbor test, the critical
  field, the exponents and central charge, the boundary conformal tower, the
  transfer-matrix spectrum and correlation lengths, the critical and uniform
  parts of the spin correlations, and the published critical data, which
  includes \SMrefs.}\BibitemShut {Stop}%
\bibitem [{\citenamefont {Fey}\ \emph {et~al.}(2019)\citenamefont {Fey},
  \citenamefont {Kapfer},\ and\ \citenamefont
  {Schmidt}}]{FeyKapferSchmidt2019}%
  \BibitemOpen
  \bibfield  {author} {\bibinfo {author} {\bibfnamefont {S.}~\bibnamefont
  {Fey}}, \bibinfo {author} {\bibfnamefont {S.~C.}\ \bibnamefont {Kapfer}},\
  and\ \bibinfo {author} {\bibfnamefont {K.~P.}\ \bibnamefont {Schmidt}},\
  }\bibfield  {title} {\bibinfo {title} {Quantum criticality of two-dimensional
  quantum magnets with long-range interactions},\ }\href
  {https://doi.org/10.1103/PhysRevLett.122.017203} {\bibfield  {journal}
  {\bibinfo  {journal} {Phys. Rev. Lett.}\ }\textbf {\bibinfo {volume} {122}},\
  \bibinfo {pages} {017203} (\bibinfo {year} {2019})}\BibitemShut {NoStop}%
\bibitem [{\citenamefont {Vodola}\ \emph {et~al.}(2016)\citenamefont {Vodola},
  \citenamefont {Lepori}, \citenamefont {Ercolessi},\ and\ \citenamefont
  {Pupillo}}]{VodolaLeporiErcolessiPupillo2016}%
  \BibitemOpen
  \bibfield  {author} {\bibinfo {author} {\bibfnamefont {D.}~\bibnamefont
  {Vodola}}, \bibinfo {author} {\bibfnamefont {L.}~\bibnamefont {Lepori}},
  \bibinfo {author} {\bibfnamefont {E.}~\bibnamefont {Ercolessi}},\ and\
  \bibinfo {author} {\bibfnamefont {G.}~\bibnamefont {Pupillo}},\ }\bibfield
  {title} {\bibinfo {title} {Long-range {Ising} and {Kitaev} models: phases,
  correlations and edge modes},\ }\href
  {https://doi.org/10.1088/1367-2630/18/1/015001} {\bibfield  {journal}
  {\bibinfo  {journal} {New J. Phys.}\ }\textbf {\bibinfo {volume} {18}},\
  \bibinfo {pages} {015001} (\bibinfo {year} {2016})}\BibitemShut {NoStop}%
\bibitem [{\citenamefont {Or{\'u}s}\ and\ \citenamefont
  {Vidal}(2008)}]{OrusVidal2008}%
  \BibitemOpen
  \bibfield  {author} {\bibinfo {author} {\bibfnamefont {R.}~\bibnamefont
  {Or{\'u}s}}\ and\ \bibinfo {author} {\bibfnamefont {G.}~\bibnamefont
  {Vidal}},\ }\bibfield  {title} {\bibinfo {title} {Infinite time-evolving
  block decimation algorithm beyond unitary evolution},\ }\href
  {https://doi.org/10.1103/PhysRevB.78.155117} {\bibfield  {journal} {\bibinfo
  {journal} {Phys. Rev. B}\ }\textbf {\bibinfo {volume} {78}},\ \bibinfo
  {pages} {155117} (\bibinfo {year} {2008})}\BibitemShut {NoStop}%
\bibitem [{\citenamefont {Pfeuty}(1970)}]{Pfeuty1970}%
  \BibitemOpen
  \bibfield  {author} {\bibinfo {author} {\bibfnamefont {P.}~\bibnamefont
  {Pfeuty}},\ }\bibfield  {title} {\bibinfo {title} {The one-dimensional
  {Ising} model with a transverse field},\ }\href
  {https://doi.org/10.1016/0003-4916(70)90270-8} {\bibfield  {journal}
  {\bibinfo  {journal} {Ann. Phys. (N.Y.)}\ }\textbf {\bibinfo {volume} {57}},\
  \bibinfo {pages} {79} (\bibinfo {year} {1970})}\BibitemShut {NoStop}%
\bibitem [{\citenamefont {Zauner-Stauber}\ \emph {et~al.}(2018)\citenamefont
  {Zauner-Stauber}, \citenamefont {Vanderstraeten}, \citenamefont {Fishman},
  \citenamefont {Verstraete},\ and\ \citenamefont
  {Haegeman}}]{ZaunerStauber2018}%
  \BibitemOpen
  \bibfield  {author} {\bibinfo {author} {\bibfnamefont {V.}~\bibnamefont
  {Zauner-Stauber}}, \bibinfo {author} {\bibfnamefont {L.}~\bibnamefont
  {Vanderstraeten}}, \bibinfo {author} {\bibfnamefont {M.~T.}\ \bibnamefont
  {Fishman}}, \bibinfo {author} {\bibfnamefont {F.}~\bibnamefont
  {Verstraete}},\ and\ \bibinfo {author} {\bibfnamefont {J.}~\bibnamefont
  {Haegeman}},\ }\bibfield  {title} {\bibinfo {title} {Variational optimization
  algorithms for uniform matrix product states},\ }\href
  {https://doi.org/10.1103/PhysRevB.97.045145} {\bibfield  {journal} {\bibinfo
  {journal} {Phys. Rev. B}\ }\textbf {\bibinfo {volume} {97}},\ \bibinfo
  {pages} {045145} (\bibinfo {year} {2018})}\BibitemShut {NoStop}%
\bibitem [{\citenamefont {Selke}(2006)}]{Selke2006CriticalBinder}%
  \BibitemOpen
  \bibfield  {author} {\bibinfo {author} {\bibfnamefont {W.}~\bibnamefont
  {Selke}},\ }\bibfield  {title} {\bibinfo {title} {Critical {Binder} cumulant
  of two-dimensional {Ising} models},\ }\href
  {https://doi.org/10.1140/epjb/e2006-00209-7} {\bibfield  {journal} {\bibinfo
  {journal} {Eur. Phys. J. B}\ }\textbf {\bibinfo {volume} {51}},\ \bibinfo
  {pages} {223} (\bibinfo {year} {2006})}\BibitemShut {NoStop}%
\bibitem [{\citenamefont {Lamacraft}\ and\ \citenamefont
  {Fendley}(2008)}]{LamacraftFendley2008}%
  \BibitemOpen
  \bibfield  {author} {\bibinfo {author} {\bibfnamefont {A.}~\bibnamefont
  {Lamacraft}}\ and\ \bibinfo {author} {\bibfnamefont {P.}~\bibnamefont
  {Fendley}},\ }\bibfield  {title} {\bibinfo {title} {Order parameter
  statistics in the critical quantum {Ising} chain},\ }\href
  {https://doi.org/10.1103/PhysRevLett.100.165706} {\bibfield  {journal}
  {\bibinfo  {journal} {Phys. Rev. Lett.}\ }\textbf {\bibinfo {volume} {100}},\
  \bibinfo {pages} {165706} (\bibinfo {year} {2008})}\BibitemShut {NoStop}%
\bibitem [{\citenamefont {Di~Francesco}\ \emph {et~al.}(1987)\citenamefont
  {Di~Francesco}, \citenamefont {Saleur},\ and\ \citenamefont
  {Zuber}}]{DiFrancescoSaleurZuber1987}%
  \BibitemOpen
  \bibfield  {author} {\bibinfo {author} {\bibfnamefont {P.}~\bibnamefont
  {Di~Francesco}}, \bibinfo {author} {\bibfnamefont {H.}~\bibnamefont
  {Saleur}},\ and\ \bibinfo {author} {\bibfnamefont {J.-B.}\ \bibnamefont
  {Zuber}},\ }\bibfield  {title} {\bibinfo {title} {Critical {Ising}
  correlation functions in the plane and on the torus},\ }\href
  {https://doi.org/10.1016/0550-3213(87)90202-1} {\bibfield  {journal}
  {\bibinfo  {journal} {Nucl. Phys. B}\ }\textbf {\bibinfo {volume} {290}},\
  \bibinfo {pages} {527} (\bibinfo {year} {1987})}\BibitemShut {NoStop}%
\bibitem [{\citenamefont
  {Binder}(1981{\natexlab{b}})}]{Binder1981CoarseGraining}%
  \BibitemOpen
  \bibfield  {author} {\bibinfo {author} {\bibfnamefont {K.}~\bibnamefont
  {Binder}},\ }\bibfield  {title} {\bibinfo {title} {Critical properties from
  {Monte Carlo} coarse graining and renormalization},\ }\href
  {https://doi.org/10.1103/PhysRevLett.47.693} {\bibfield  {journal} {\bibinfo
  {journal} {Phys. Rev. Lett.}\ }\textbf {\bibinfo {volume} {47}},\ \bibinfo
  {pages} {693} (\bibinfo {year} {1981}{\natexlab{b}})}\BibitemShut {NoStop}%
\bibitem [{\citenamefont {Calabrese}\ and\ \citenamefont
  {Cardy}(2004)}]{CalabreseCardy2004}%
  \BibitemOpen
  \bibfield  {author} {\bibinfo {author} {\bibfnamefont {P.}~\bibnamefont
  {Calabrese}}\ and\ \bibinfo {author} {\bibfnamefont {J.}~\bibnamefont
  {Cardy}},\ }\bibfield  {title} {\bibinfo {title} {Entanglement entropy and
  quantum field theory},\ }\href
  {https://doi.org/10.1088/1742-5468/2004/06/P06002} {\bibfield  {journal}
  {\bibinfo  {journal} {J. Stat. Mech.}\ }\textbf {\bibinfo {volume} {2004}},\
  \bibinfo {pages} {P06002} (\bibinfo {year} {2004})}\BibitemShut {NoStop}%
\bibitem [{\citenamefont {L{\"a}uchli}(2013)}]{Lauchli2013}%
  \BibitemOpen
  \bibfield  {author} {\bibinfo {author} {\bibfnamefont {A.~M.}\ \bibnamefont
  {L{\"a}uchli}},\ }\href {https://doi.org/10.48550/arXiv.1303.0741} {\bibinfo
  {title} {Operator content of real-space entanglement spectra at conformal
  critical points}} (\bibinfo {year} {2013}),\ \Eprint
  {https://arxiv.org/abs/1303.0741} {arXiv:1303.0741 [cond-mat.stat-mech]}
  \BibitemShut {NoStop}%
\bibitem [{\citenamefont {Huang}\ \emph {et~al.}(2024)\citenamefont {Huang},
  \citenamefont {Zhang}, \citenamefont {L{\"a}uchli}, \citenamefont {Haegeman},
  \citenamefont {Verstraete},\ and\ \citenamefont
  {Vanderstraeten}}]{Huang2024ConformalBoundaries}%
  \BibitemOpen
  \bibfield  {author} {\bibinfo {author} {\bibfnamefont {R.-Z.}\ \bibnamefont
  {Huang}}, \bibinfo {author} {\bibfnamefont {L.}~\bibnamefont {Zhang}},
  \bibinfo {author} {\bibfnamefont {A.~M.}\ \bibnamefont {L{\"a}uchli}},
  \bibinfo {author} {\bibfnamefont {J.}~\bibnamefont {Haegeman}}, \bibinfo
  {author} {\bibfnamefont {F.}~\bibnamefont {Verstraete}},\ and\ \bibinfo
  {author} {\bibfnamefont {L.}~\bibnamefont {Vanderstraeten}},\ }\bibfield
  {title} {\bibinfo {title} {Emergent conformal boundaries from
  finite-entanglement scaling in matrix product states},\ }\href
  {https://doi.org/10.1103/PhysRevLett.132.086503} {\bibfield  {journal}
  {\bibinfo  {journal} {Phys. Rev. Lett.}\ }\textbf {\bibinfo {volume} {132}},\
  \bibinfo {pages} {086503} (\bibinfo {year} {2024})}\BibitemShut {NoStop}%
\bibitem [{\citenamefont {Cardy}\ and\ \citenamefont
  {Tonni}(2016)}]{CardyTonni2016}%
  \BibitemOpen
  \bibfield  {author} {\bibinfo {author} {\bibfnamefont {J.}~\bibnamefont
  {Cardy}}\ and\ \bibinfo {author} {\bibfnamefont {E.}~\bibnamefont {Tonni}},\
  }\bibfield  {title} {\bibinfo {title} {Entanglement {Hamiltonians} in
  two-dimensional conformal field theory},\ }\href
  {https://doi.org/10.1088/1742-5468/2016/12/123103} {\bibfield  {journal}
  {\bibinfo  {journal} {J. Stat. Mech.}\ }\textbf {\bibinfo {volume} {2016}},\
  \bibinfo {pages} {123103} (\bibinfo {year} {2016})}\BibitemShut {NoStop}%
\bibitem [{\citenamefont {Liu}\ \emph {et~al.}(2024)\citenamefont {Liu},
  \citenamefont {Shimizu}, \citenamefont {Ueda},\ and\ \citenamefont
  {Oshikawa}}]{LiuShimizuUedaOshikawa2024}%
  \BibitemOpen
  \bibfield  {author} {\bibinfo {author} {\bibfnamefont {Y.}~\bibnamefont
  {Liu}}, \bibinfo {author} {\bibfnamefont {H.}~\bibnamefont {Shimizu}},
  \bibinfo {author} {\bibfnamefont {A.}~\bibnamefont {Ueda}},\ and\ \bibinfo
  {author} {\bibfnamefont {M.}~\bibnamefont {Oshikawa}},\ }\bibfield  {title}
  {\bibinfo {title} {Finite-size corrections to the energy spectra of gapless
  one-dimensional systems in the presence of boundaries},\ }\href
  {https://doi.org/10.21468/SciPostPhys.17.4.099} {\bibfield  {journal}
  {\bibinfo  {journal} {SciPost Phys.}\ }\textbf {\bibinfo {volume} {17}},\
  \bibinfo {pages} {099} (\bibinfo {year} {2024})}\BibitemShut {NoStop}%
\bibitem [{\citenamefont {Schneider}\ \emph {et~al.}(2025)\citenamefont
  {Schneider}, \citenamefont {Ueda}, \citenamefont {Liu}, \citenamefont
  {L{\"a}uchli}, \citenamefont {Oshikawa},\ and\ \citenamefont
  {Tagliacozzo}}]{Schneider2025SelfCongruent}%
  \BibitemOpen
  \bibfield  {author} {\bibinfo {author} {\bibfnamefont {J.~T.}\ \bibnamefont
  {Schneider}}, \bibinfo {author} {\bibfnamefont {A.}~\bibnamefont {Ueda}},
  \bibinfo {author} {\bibfnamefont {Y.}~\bibnamefont {Liu}}, \bibinfo {author}
  {\bibfnamefont {A.~M.}\ \bibnamefont {L{\"a}uchli}}, \bibinfo {author}
  {\bibfnamefont {M.}~\bibnamefont {Oshikawa}},\ and\ \bibinfo {author}
  {\bibfnamefont {L.}~\bibnamefont {Tagliacozzo}},\ }\bibfield  {title}
  {\bibinfo {title} {Self-congruent point in critical matrix product states: An
  effective field theory for finite-entanglement scaling},\ }\href
  {https://doi.org/10.21468/SciPostPhys.18.4.142} {\bibfield  {journal}
  {\bibinfo  {journal} {SciPost Phys.}\ }\textbf {\bibinfo {volume} {18}},\
  \bibinfo {pages} {142} (\bibinfo {year} {2025})}\BibitemShut {NoStop}%
\bibitem [{\citenamefont {Deng}\ \emph {et~al.}(2005)\citenamefont {Deng},
  \citenamefont {Porras},\ and\ \citenamefont {Cirac}}]{DengPorrasCirac2005}%
  \BibitemOpen
  \bibfield  {author} {\bibinfo {author} {\bibfnamefont {X.-L.}\ \bibnamefont
  {Deng}}, \bibinfo {author} {\bibfnamefont {D.}~\bibnamefont {Porras}},\ and\
  \bibinfo {author} {\bibfnamefont {J.~I.}\ \bibnamefont {Cirac}},\ }\bibfield
  {title} {\bibinfo {title} {Effective spin quantum phases in systems of
  trapped ions},\ }\href {https://doi.org/10.1103/PhysRevA.72.063407}
  {\bibfield  {journal} {\bibinfo  {journal} {Phys. Rev. A}\ }\textbf {\bibinfo
  {volume} {72}},\ \bibinfo {pages} {063407} (\bibinfo {year}
  {2005})}\BibitemShut {NoStop}%
\bibitem [{\citenamefont {Hastings}\ and\ \citenamefont
  {Koma}(2006)}]{HastingsKoma2006}%
  \BibitemOpen
  \bibfield  {author} {\bibinfo {author} {\bibfnamefont {M.~B.}\ \bibnamefont
  {Hastings}}\ and\ \bibinfo {author} {\bibfnamefont {T.}~\bibnamefont
  {Koma}},\ }\bibfield  {title} {\bibinfo {title} {Spectral gap and exponential
  decay of correlations},\ }\href {https://doi.org/10.1007/s00220-006-0030-4}
  {\bibfield  {journal} {\bibinfo  {journal} {Commun. Math. Phys.}\ }\textbf
  {\bibinfo {volume} {265}},\ \bibinfo {pages} {781} (\bibinfo {year}
  {2006})}\BibitemShut {NoStop}%
\bibitem [{\citenamefont {Porras}\ and\ \citenamefont
  {Cirac}(2004)}]{PorrasCirac2004}%
  \BibitemOpen
  \bibfield  {author} {\bibinfo {author} {\bibfnamefont {D.}~\bibnamefont
  {Porras}}\ and\ \bibinfo {author} {\bibfnamefont {J.~I.}\ \bibnamefont
  {Cirac}},\ }\bibfield  {title} {\bibinfo {title} {Effective quantum spin
  systems with trapped ions},\ }\href
  {https://doi.org/10.1103/PhysRevLett.92.207901} {\bibfield  {journal}
  {\bibinfo  {journal} {Phys. Rev. Lett.}\ }\textbf {\bibinfo {volume} {92}},\
  \bibinfo {pages} {207901} (\bibinfo {year} {2004})}\BibitemShut {NoStop}%
\bibitem [{\citenamefont {Islam}\ \emph {et~al.}(2013)\citenamefont {Islam},
  \citenamefont {Senko}, \citenamefont {Campbell}, \citenamefont {Korenblit},
  \citenamefont {Smith}, \citenamefont {Lee}, \citenamefont {Edwards},
  \citenamefont {Wang}, \citenamefont {Freericks},\ and\ \citenamefont
  {Monroe}}]{Islam2013}%
  \BibitemOpen
  \bibfield  {author} {\bibinfo {author} {\bibfnamefont {R.}~\bibnamefont
  {Islam}}, \bibinfo {author} {\bibfnamefont {C.}~\bibnamefont {Senko}},
  \bibinfo {author} {\bibfnamefont {W.~C.}\ \bibnamefont {Campbell}}, \bibinfo
  {author} {\bibfnamefont {S.}~\bibnamefont {Korenblit}}, \bibinfo {author}
  {\bibfnamefont {J.}~\bibnamefont {Smith}}, \bibinfo {author} {\bibfnamefont
  {A.}~\bibnamefont {Lee}}, \bibinfo {author} {\bibfnamefont {E.~E.}\
  \bibnamefont {Edwards}}, \bibinfo {author} {\bibfnamefont {C.-C.~J.}\
  \bibnamefont {Wang}}, \bibinfo {author} {\bibfnamefont {J.~K.}\ \bibnamefont
  {Freericks}},\ and\ \bibinfo {author} {\bibfnamefont {C.}~\bibnamefont
  {Monroe}},\ }\bibfield  {title} {\bibinfo {title} {Emergence and frustration
  of magnetism with variable-range interactions in a quantum simulator},\
  }\href {https://doi.org/10.1126/science.1232296} {\bibfield  {journal}
  {\bibinfo  {journal} {Science}\ }\textbf {\bibinfo {volume} {340}},\ \bibinfo
  {pages} {583} (\bibinfo {year} {2013})}\BibitemShut {NoStop}%
\bibitem [{\citenamefont {Monroe}\ \emph {et~al.}(2021)\citenamefont {Monroe},
  \citenamefont {Campbell}, \citenamefont {Duan}, \citenamefont {Gong},
  \citenamefont {Gorshkov}, \citenamefont {Hess}, \citenamefont {Islam},
  \citenamefont {Kim}, \citenamefont {Linke}, \citenamefont {Pagano},
  \citenamefont {Richerme}, \citenamefont {Senko},\ and\ \citenamefont
  {Yao}}]{Monroe2021}%
  \BibitemOpen
  \bibfield  {author} {\bibinfo {author} {\bibfnamefont {C.}~\bibnamefont
  {Monroe}}, \bibinfo {author} {\bibfnamefont {W.~C.}\ \bibnamefont
  {Campbell}}, \bibinfo {author} {\bibfnamefont {L.-M.}\ \bibnamefont {Duan}},
  \bibinfo {author} {\bibfnamefont {Z.-X.}\ \bibnamefont {Gong}}, \bibinfo
  {author} {\bibfnamefont {A.~V.}\ \bibnamefont {Gorshkov}}, \bibinfo {author}
  {\bibfnamefont {P.~W.}\ \bibnamefont {Hess}}, \bibinfo {author}
  {\bibfnamefont {R.}~\bibnamefont {Islam}}, \bibinfo {author} {\bibfnamefont
  {K.}~\bibnamefont {Kim}}, \bibinfo {author} {\bibfnamefont {N.~M.}\
  \bibnamefont {Linke}}, \bibinfo {author} {\bibfnamefont {G.}~\bibnamefont
  {Pagano}}, \bibinfo {author} {\bibfnamefont {P.}~\bibnamefont {Richerme}},
  \bibinfo {author} {\bibfnamefont {C.}~\bibnamefont {Senko}},\ and\ \bibinfo
  {author} {\bibfnamefont {N.~Y.}\ \bibnamefont {Yao}},\ }\bibfield  {title}
  {\bibinfo {title} {Programmable quantum simulations of spin systems with
  trapped ions},\ }\href {https://doi.org/10.1103/RevModPhys.93.025001}
  {\bibfield  {journal} {\bibinfo  {journal} {Rev. Mod. Phys.}\ }\textbf
  {\bibinfo {volume} {93}},\ \bibinfo {pages} {025001} (\bibinfo {year}
  {2021})}\BibitemShut {NoStop}%
\bibitem [{\citenamefont {Li}\ \emph {et~al.}(2023)\citenamefont {Li},
  \citenamefont {Wu}, \citenamefont {Mei}, \citenamefont {Yao}, \citenamefont
  {Lian}, \citenamefont {Cai}, \citenamefont {Wang}, \citenamefont {Qi},
  \citenamefont {Yao}, \citenamefont {He}, \citenamefont {Zhou},\ and\
  \citenamefont {Duan}}]{LiWuMeiEtAl2023}%
  \BibitemOpen
  \bibfield  {author} {\bibinfo {author} {\bibfnamefont {B.-W.}\ \bibnamefont
  {Li}}, \bibinfo {author} {\bibfnamefont {Y.-K.}\ \bibnamefont {Wu}}, \bibinfo
  {author} {\bibfnamefont {Q.-X.}\ \bibnamefont {Mei}}, \bibinfo {author}
  {\bibfnamefont {R.}~\bibnamefont {Yao}}, \bibinfo {author} {\bibfnamefont
  {W.-Q.}\ \bibnamefont {Lian}}, \bibinfo {author} {\bibfnamefont {M.-L.}\
  \bibnamefont {Cai}}, \bibinfo {author} {\bibfnamefont {Y.}~\bibnamefont
  {Wang}}, \bibinfo {author} {\bibfnamefont {B.-X.}\ \bibnamefont {Qi}},
  \bibinfo {author} {\bibfnamefont {L.}~\bibnamefont {Yao}}, \bibinfo {author}
  {\bibfnamefont {L.}~\bibnamefont {He}}, \bibinfo {author} {\bibfnamefont
  {Z.-C.}\ \bibnamefont {Zhou}},\ and\ \bibinfo {author} {\bibfnamefont
  {L.-M.}\ \bibnamefont {Duan}},\ }\bibfield  {title} {\bibinfo {title}
  {Probing critical behavior of long-range transverse-field {Ising} model
  through quantum {Kibble--Zurek} mechanism},\ }\href
  {https://doi.org/10.1103/PRXQuantum.4.010302} {\bibfield  {journal} {\bibinfo
   {journal} {PRX Quantum}\ }\textbf {\bibinfo {volume} {4}},\ \bibinfo {pages}
  {010302} (\bibinfo {year} {2023})}\BibitemShut {NoStop}%
\bibitem [{\citenamefont {Yang}(2026{\natexlab{b}})}]{DataZenodo}%
  \BibitemOpen
  \bibfield  {author} {\bibinfo {author} {\bibfnamefont {Q.}~\bibnamefont
  {Yang}},\ }\href {https://doi.org/10.5281/zenodo.25004663} {\bibinfo {title}
  {Data and analysis scripts for ``{Resolving the Criticality of the Long-Range
  Antiferromagnetic Ising Chain by Finite-Size Scaling with Infinite Boundary
  Conditions}''}},\ \bibinfo {howpublished} {{Zenodo}} (\bibinfo {year}
  {2026}{\natexlab{b}}),\ \bibinfo {note}
  {\href{https://doi.org/10.5281/zenodo.25004663}{doi:10.5281/zenodo.25004663}}\BibitemShut
  {NoStop}%
\bibitem [{\citenamefont {Mikhak}\ and\ \citenamefont
  {Zarkesh}(1994)}]{MikhakZarkesh1994PLB}%
  \BibitemOpen
  \bibfield  {author} {\bibinfo {author} {\bibfnamefont {B.}~\bibnamefont
  {Mikhak}}\ and\ \bibinfo {author} {\bibfnamefont {A.~M.}\ \bibnamefont
  {Zarkesh}},\ }\bibfield  {title} {\bibinfo {title} {The perturbative
  calculation of the spin-spin correlation function in the two-dimensional
  {Ising} model},\ }\href {https://doi.org/10.1016/0370-2693(94)91062-6}
  {\bibfield  {journal} {\bibinfo  {journal} {Phys. Lett. B}\ }\textbf
  {\bibinfo {volume} {331}},\ \bibinfo {pages} {342} (\bibinfo {year}
  {1994})}\BibitemShut {NoStop}%
\end{thebibliography}%

\FloatBarrier
\onecolumngrid
\vspace{0.5cm}
\noindent
\begin{center}
\textbf{End Matter}\\ \vspace{0.2cm}
\end{center}
\twocolumngrid
\label{sec:end-matter}

\paragraph{Irrelevance of the long-range tail.}
Here we show that the long-range tail is irrelevant at the Ising fixed point.  In
the rotated frame, the Hamiltonian
$H=\sum_i\sum_rJ_rX_iX_{i+r}-\Gamma\sum_iZ_i$, with $J_r=(-1)^rr^{-(1+\sigma)}$,
is invariant under translation $\mathcal T$ by one site and global spin flip
$P=\prod_iZ_i$.  Retaining the components near momenta $0$ and $\pi$, we decompose the lattice spin as 
\begin{equation}
X_j=a_\phi\,\phi(x)+(-1)^j\,m(x)+\dots ,
\label{eq:decomp}
\end{equation}
with $x$ the position of site $j$ and $a_\phi$ a nonuniversal amplitude.  Under $(\mathcal T,P)$ of the rotated frame, the order parameter $\phi$ transforms as
$(+,-)$, the uniform magnetization $m$ of the original frame as $(-,-)$, and the energy density $\varepsilon$ as $(+,+)$.

The uniform mode $m$ is gapped.  In the original frame,
the couplings $r^{-(1+\sigma)}=(-1)^rJ_r$ favor the N\'eel order, and their Fourier
transform $J(k)=2\sum_rr^{-(1+\sigma)}\cos kr$ decreases strictly from $k=0$
to $k=\pi$.  The power law is a positive superposition of exponentials,
$r^{-(1+\sigma)}\propto\int_0^\infty\mathrm{d}\kappa\,\kappa^{\sigma}e^{-\kappa r}$,
and each sum $\sum_re^{-\kappa r}\cos kr$ decreases on $(0,\pi)$.  For
$\sigma>0$, $J(0)=2\zeta(1+\sigma)$ is finite, with $\zeta$ the Riemann zeta function, and a modulation with the quantum
numbers of $m$ costs a finite exchange energy.  Near $k=0$, $J(k)$ has a cusp, $J(k)\simeq J(0)-\beta|k|^\sigma$ with $\beta>0$,
and $J(k)\simeq J(0)+k^2\ln|k|$ at $\sigma=2$.  The propagator $G_m=\langle mm\rangle$
of the gapped field $m$ is a smooth function of $J(k)$, so the cusp gives $G_m$
the power law $r^{-(1+\sigma)}$ of the coupling.  At equal times,
$G_m=-A_\infty$ of Eq.~\eqref{eq:corr} [Fig.~\ref{fig:twobranch}(c)].

Inserting Eq.~\eqref{eq:decomp} into the tail gives the terms
$a_\phi^2J_r\,\phi\phi$ and $(-1)^rJ_r\,mm$.  The cross terms carry the factor
$(-1)^i$ and cancel in the sum over $i$.  The coefficient $J_r$ of $\phi\phi$
alternates, and its generating function $F_J(z)={\rm Li}_{1+\sigma}(-z)/z$ is
analytic at $z=e^{ik}=1$, at momentum $0$.  The $\phi\phi$ term therefore shifts the thermal coupling (absorbed into $\Gamma_c$) and the velocity, and adds irrelevant higher-gradient terms.  The coefficient $(-1)^rJ_r=r^{-(1+\sigma)}$
of $mm$ has a fixed sign and keeps the power-law tail.

The operators of the critical sector are even under $\mathcal T$, and $m$ is
odd, so $m$ couples to the critical sector only through even powers.  The lowest power, $m^2$, is even under $P$ and couples to the energy density, the lowest $P$-even operator other than the identity, through the term $h\int\mathrm{d}x\,\mathrm{d}\tau\,m^2\varepsilon$.  Integrating out $m$
at second order in $h$ generates a correction to the action of the critical theory,
\begin{equation}
\delta\mathcal S=-\frac{h^2}{2}\int\mathrm{d}^2\mathbf{x}\,\mathrm{d}^2\mathbf{x}'\,
\varepsilon(\mathbf{x})\,\varepsilon(\mathbf{x}')\,C_{m^2}(\mathbf{x}-\mathbf{x}'),
\label{eq:dS2}
\end{equation}
with $\mathbf{x}=(x,\tau)$ and $C_{m^2}=\langle m^2m^2\rangle_c=2G_m^2$ at
Gaussian order.  The propagator
$G_m(r,\tau)\simeq r^{-(1+\sigma)}f(\tau)$ decays in $\tau$ on the time scale
of the inverse gap, and the integral over the time difference gives an
interaction at equal times,
\begin{equation}
\delta\mathcal S=-K\int\mathrm{d}\tau\,\mathrm{d}x\,\mathrm{d}x'\,
\frac{\varepsilon(x,\tau)\,\varepsilon(x',\tau)}{|x-x'|^{2(1+\sigma)}},
\label{eq:dSLR}
\end{equation}
with $K\propto h^2\int\mathrm{d}\tau\,f(\tau)^2$.  Beyond Gaussian order, the
neighborhoods of $x$ and $x'$ are still connected by at least two propagators,
because $\mathcal T$ forbids the odd number of fields $m$ that a single
propagator leaves in each neighborhood.  Under
$(x,x',\tau)\to(s x,s x',s\tau)$, the measure scales as $s^3$,
the two energy densities as $s^{-2\Delta_\varepsilon}$ with
$\Delta_\varepsilon=1$, and the kernel as $s^{-2(1+\sigma)}$.  The
renormalization-group eigenvalue is $y=3-2\Delta_\varepsilon-2(1+\sigma)=-(1+2\sigma)$.
The induced long-range interaction is therefore irrelevant at the Ising fixed
point for all $\sigma>0$.

\paragraph{Uniform part of the spin correlations.}
The expansion of $G_m$ in powers of the cusp also determines the form of the
correction to the leading power-law decay of $A_\infty(r)$ in
Eq.~\eqref{eq:corr}.  The square of the cusp, $|k|^{2\sigma}$, gives the first
correction $r^{-(1+2\sigma)}$.  At $\sigma=1$, $J(k)=\pi^2/3-\pi|k|+k^2/2$
exactly.  The square $k^2$ is analytic, and the first correction comes from
$|k|^3$.  This correction decays as $r^{-4}$, smaller than the leading term by
a factor $r^{-2}$.  At $\sigma=1$, we therefore fit $A(1+b\,r^{-2})$.  At
$\sigma=2$, the square $k^4\ln^2|k|$ gives $r^{-5}\ln r$.  The data do not
resolve the logarithm, and we fit $A(1+b\,r^{-2})$.

\paragraph{Hypothesis test.}
We test whether the four estimates of $U^*$ are jointly consistent with
$U^*_{\rm Ising}$.  Computed from the unrounded values, the normalized deviations $(U^*-U^*_{\rm Ising})/\delta U^*$, with $\delta U^*$ the standard error,  are $\UstarNDSigTwo$, $\UstarNDSigOne$, $\UstarNDSigHalf$, and $\UstarNDSigQuarter$ at $\sigma=2$, $1$, $1/2$, and $1/4$, respectively.  The sum of their squares is $\UstarChiSq$ for four degrees of freedom.  Assuming independent Gaussian
errors, this corresponds to a $p$-value of $\UstarPValue$ in a chi-squared test,
indicating good agreement with the Ising CFT prediction.

\paragraph{Extrapolation of the crossings.}
For $\chi=\ChiLadderMin$--$\ChiLadderMax$, the crossing values $U_\times(L,\chi)$ differ from their limits as $\chi\to\infty$ by up to $\FixedLMaxDev$, \FixedLRatioLoWord{} to \FixedLRatioHiWord{} times the estimated uncertainty in $U^*$ at the same $\sigma$.  The corresponding deviation vanishes as $L/\xi_\chi\to0$.  To extrapolate to $\chi\to\infty$ at
fixed $L$, we fit
\begin{equation}
U_\times(L,\chi)=U_\times(L)+w_1(L)\,q+w_2q^2+\dots ,
\label{eq:inner}
\end{equation}
with an intercept $U_\times(L)$ for every $L$, using the scaling variable
$q=2L/\xi_{\rm anti}$, the length of the longer interval in units of
$\xi_{\rm anti}$.  The length $\xi_{\rm anti}$ is the inverse of the
leading level of the even transfer-matrix sector that is antisymmetric under
the exchange of the ket and bra layers.  We choose this length because it
diverges as $\chi\to\infty$ and, unlike $\xi_\chi$, varies smoothly with
$\Gamma$ near the crossings, so that the crossings at fixed $L$ lie on a single
smooth curve in $q$ (SM, Sec.~\textcolor{blue}{S6}).  Corrections to scaling make the slope $w_1(L)$
depend on $L$.  The leading correction to scaling, $L^{-3/4}$, motivates the
form $w_1(L)=w_1+w'L^{-3/4}$.  We also consider a more slowly decaying
correction, $w_1(L)=w_1+w'L^{-1/2}$, and an independent slope for every $L$.
All three forms of the slope pass the prediction tests for each $\sigma$. However, the extrapolation in $L$ amplifies the small differences between their intercepts, so that the choice of slope form changes the extrapolated value of $U^*$ by $\SlopeFormDiffRange$ (SM, Sec.~\textcolor{blue}{S3}).
We therefore include all three forms in our analysis and additionally vary the
fitting range in $q$.

We extrapolate the crossing fields $\Gamma_\times(L,\chi)$ in the same two steps, first in $\chi$ at fixed $L$ and then in $L$.  Near $\Gamma_c$, the cumulants change with $\Gamma$ at a rate
proportional to $L^{1/\nu}$, so a correction to the cumulants moves their
crossing by an amount proportional to this correction times
$L^{-1/\nu}=L^{-1}$.
The corrections in $L$ to $\Gamma_\times$ are thus those to $U_\times$ multiplied by $L^{-1}$ [Eq.~\eqref{eq:outer}].  At fixed
$L$, we therefore fit
$\Gamma_\times(L,\chi)=\Gamma_\times(L)+L^{-1}(d_1q+d_2q^2)$, with $d_1$ and
$d_2$ common to all $L$.  A slope that depends on $L$, as for $U_\times$,
changes $\Gamma_c$ by less than \GammacSlopeShiftHalfWord{} a standard error (SM, Sec.~\textcolor{blue}{S3}).  Since the factor $L^{-1}$ assumes $\nu=1$, we also
fit without it.

To take the limit $L\to\infty$, we fit Eq.~\eqref{eq:outer} to the intercepts $U_\times(L)$ and $\Gamma_\times(L)$ with $L\geq\LMin$.  The irrelevant
interaction of the tail adds the correction $L^{-(1+2\sigma)}$ to
$U_\times(L)$.  At $\sigma=1/4$, this correction has the same power as the $u_2$ term and is absorbed into it.  At $\sigma=1/2$, the correction has the
power $L^{-2}$ of the correction from the irrelevant operators of dimension
$4$.  The interaction of the tail mixes with these operators and gives the
correction $L^{-2}\ln L$, beyond the order of Eq.~\eqref{eq:outer}.
Other possible logarithmic corrections~\cite{MikhakZarkesh1994PLB} cannot be distinguished
from the power-law corrections of Eq.~\eqref{eq:outer} over our range of $L$ and are absorbed by them.

The error of $U^*$ combines the spread over the fits of Eq.~\eqref{eq:inner} with the shifts obtained when the largest bond dimension is dropped or the fit of Eq.~\eqref{eq:outer} is changed.  Of these changes, adding a correction to Eq.~\eqref{eq:outer} gives the largest shift.  The error of $\Gamma_c$
has two parts.  The first, which accounts for almost all of the error, is the spread of $\Gamma_c$ over fits with and without the factor $L^{-1}$ and with different fitting ranges in $q$.  The second is the shift of
$\Gamma_c$ when the largest bond dimension is dropped or the fit of
Eq.~\eqref{eq:outer} is changed.  For the
nearest-neighbor chain, the same procedure gives $U^*=\UstarNN$ and
$\Gamma_c=\GammacNN$, which agree with the exact values within $\NNNDMax$ standard errors.  The
SM gives the fits and tests for $U^*$ and $\Gamma_c$
(Sec.~\textcolor{blue}{S3}).

\onecolumngrid
\newpage\null\thispagestyle{empty}\AddToShipoutPictureFG*{\AtPageLowerLeft{\includegraphics[page=1,width=\paperwidth,height=\paperheight]{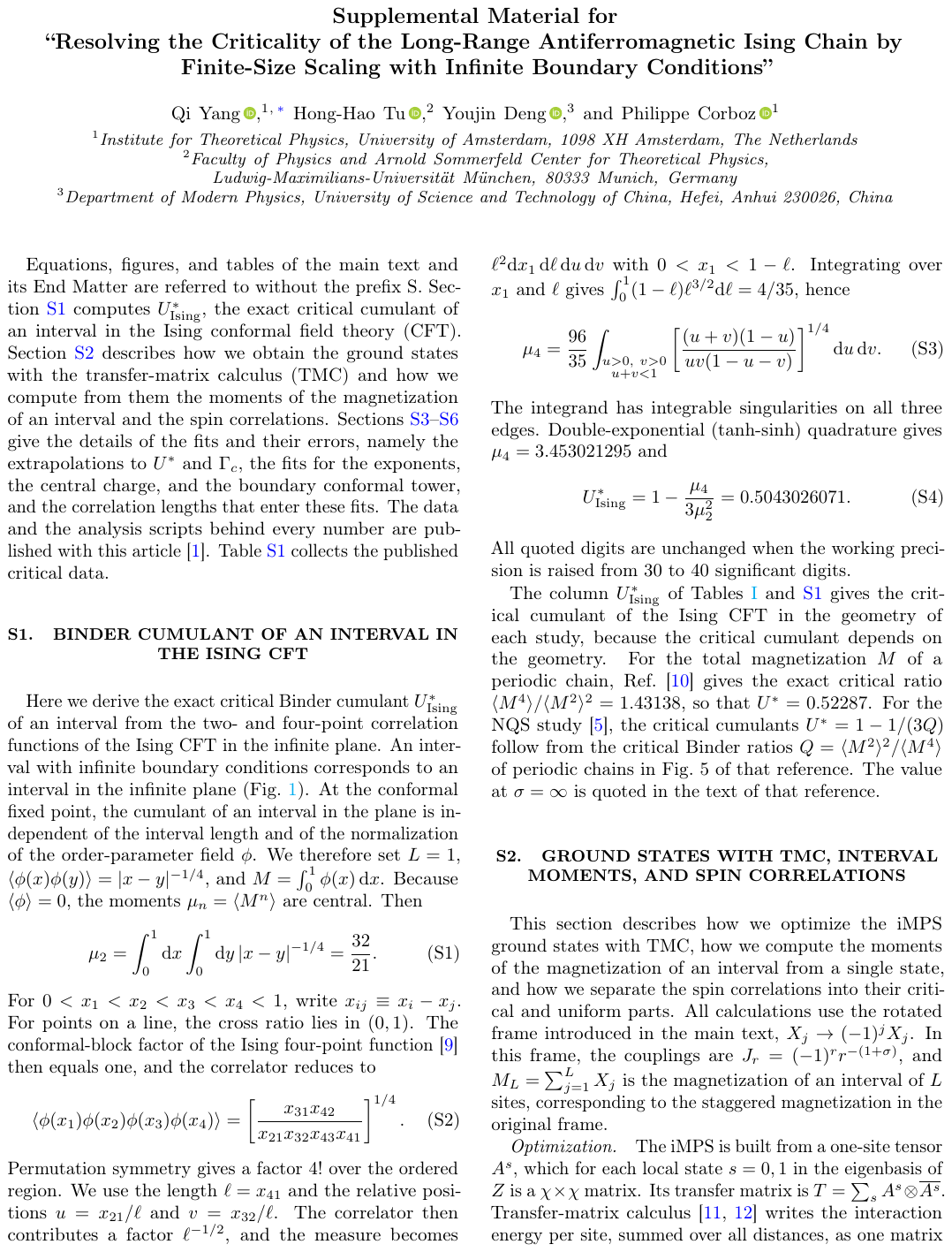}}}
\newpage\null\thispagestyle{empty}\AddToShipoutPictureFG*{\AtPageLowerLeft{\includegraphics[page=2,width=\paperwidth,height=\paperheight]{prl_supplement.pdf}}}
\newpage\null\thispagestyle{empty}\AddToShipoutPictureFG*{\AtPageLowerLeft{\includegraphics[page=3,width=\paperwidth,height=\paperheight]{prl_supplement.pdf}}}
\newpage\null\thispagestyle{empty}\AddToShipoutPictureFG*{\AtPageLowerLeft{\includegraphics[page=4,width=\paperwidth,height=\paperheight]{prl_supplement.pdf}}}
\newpage\null\thispagestyle{empty}\AddToShipoutPictureFG*{\AtPageLowerLeft{\includegraphics[page=5,width=\paperwidth,height=\paperheight]{prl_supplement.pdf}}}
\newpage\null\thispagestyle{empty}\AddToShipoutPictureFG*{\AtPageLowerLeft{\includegraphics[page=6,width=\paperwidth,height=\paperheight]{prl_supplement.pdf}}}
\newpage\null\thispagestyle{empty}\AddToShipoutPictureFG*{\AtPageLowerLeft{\includegraphics[page=7,width=\paperwidth,height=\paperheight]{prl_supplement.pdf}}}
\clearpage
\end{document}